\documentclass[10pt,journal]{IEEEtran}

\usepackage{tgtermes}
\usepackage{amsmath,amssymb,amsthm}
\usepackage{graphicx}
\usepackage{subfigure}
\usepackage{booktabs,array}
\usepackage{multirow}
\usepackage{makecell}
\usepackage{enumitem}
\usepackage{balance}
\usepackage{url}
\usepackage[hidelinks]{hyperref}

\theoremstyle{plain}
\newtheorem{theorem}{Theorem}
\newtheorem{lemma}[theorem]{Lemma}
\newtheorem{corollary}[theorem]{Corollary}
\newtheorem{proposition}[theorem]{Proposition}

\theoremstyle{definition}
\newtheorem{construction}{Construction}
\newtheorem{remark}[theorem]{Remark}
\newtheorem{example}[theorem]{Example}

\newcommand{\Fp}{\mathbb{F}_{p}}
\newcommand{\Fq}{\mathbb{F}_{q}}
\newcommand{\Zp}{\mathbb{Z}_{p}}
\newcommand{\ZN}{\mathbb{Z}_{N}}
\newcommand{\ii}{\mathrm{i}}

\newcommand{\opt}{\mathrm{opt}}
\newcommand{\dist}{\operatorname{dist}}

\begin{document}

\title{Constructions of Asymptotically Optimal Doppler-Resilient Complementary Sequence Sets with Low Ambiguity Zones}

\author{Chenkun Xie, Ziling Heng \thanks{C. Xie and Z. Heng are with the School of Science, Chang'an University, Xi'an 710064, China (email: 13095999956@163.com, zilingheng@chd.edu.cn). }}

\markboth{Exact Integer-Parameter LAZ-DRCSS Constructions}%
{Exact Integer-Parameter LAZ-DRCSS Constructions}

\maketitle

\begin{abstract}

Sequences with excellent ambiguity functions are highly desirable in radar
detection and modern wireless communications. Doppler-resilient complementary
sequence sets (DRCSSs) suppress ambiguity-function sidelobes by summing the
ambiguity functions of their constituent subsequences within prescribed low
ambiguity zones (LAZs). However, constructions specifically tailored to
DRCSSs with prescribed LAZs remain relatively scarce. In particular,
explicit families that provide flexible parameter tradeoffs for both
periodic and aperiodic AFs are still limited. In this paper, we construct
four classes of asymptotically optimal
LAZ-DRCSSs with new parameters based on linear, quadratic, binomial, and
fractional linear functions. For each construction, the maximum periodic and aperiodic
ambiguity magnitudes are determined explicitly.
All four proposed families admit parameter choices that are asymptotically
optimal in both the periodic and aperiodic cases and provide new parameter sets with flexible
tradeoffs among set size, flock size, sequence length, and LAZ width.
\end{abstract}


\section{Introduction}

Sequence design is a common enabling technique for synchronization,
channel estimation, interference suppression, ranging, and radar detection.
MIMO radar uses waveform diversity across antennas to improve detection
and parameter estimation \cite{li2007mimo}. Integrated sensing and
communication (ISAC) shares hardware, spectrum, and waveforms between
communication and sensing \cite{liu2022isac}. Phase-coded waveform design
and ambiguity-function (AF) shaping have therefore received sustained
attention \cite{benedetto2009}. Optimization methods can shape the AF
through complex quartic optimization \cite{aubry2013} or reduce local
sidelobe peaks \cite{yang2019}. The conventional correlation criterion
requires an impulse-like autocorrelation and negligible cross-correlation.
The Welch bound shows that a fully ideal nontrivial sequence set cannot
exist \cite{welch1974}. This limitation motivates structured sequence sets
whose correlation and AF properties are controlled by algebraic design.
Finite-field and Weil-representation constructions provide representative
examples \cite{ding2013,wanggong2011}.

Complementary design avoids the difficulty of making every individual
autocorrelation impulse-like. Instead, several sequences are treated as one
design object, and their correlation functions are summed so that individual
sidelobes cancel. Golay introduced binary complementary pairs
\cite{golay1961}, for which the sum of aperiodic autocorrelations vanishes
at every nonzero delay, and Turyn analyzed their ambiguity-function
properties \cite{turyn1963}. Tseng and Liu extended complementary pairs to
complementary sets containing multiple constituent sequences
\cite{tseng1972}. In such a set, the sum of the correlations determines
the complementary response, providing a basis for low-sidelobe
multi-waveform design.
To relax full-domain correlation requirements, Fan \emph{et al.} introduced
binary sequences with a zero correlation zone \cite{fan1999}.
Binary sequence families with rigorously bounded low AF magnitudes
provide a low-alphabet alternative \cite{bao2025}. Classical complementary
design nevertheless targets zero-Doppler correlation; strict full-domain
requirements can restrict the set size, and a Doppler mismatch can
disturb the cancellation.

Doppler resilience introduces a second dimension. In high-mobility
scenarios, propagation delay and Doppler shift jointly determine the
matched-filter output. Doppler mismatch imposes a phase rotation that
varies across sequence positions, so ideal zero-Doppler correlation does
not guarantee low AF sidelobes. The AF characterizes this joint
delay--Doppler response. For sequence sets, low auto-AF sidelobes improve
delay--Doppler resolvability and reduce false detections, whereas low
cross-AF levels control interference among users, channels, or waveform
hypotheses.

Several waveform strategies have been developed for Doppler resilience.
Pezeshki \emph{et al.} designed Doppler-resilient Golay waveforms by
ordering pulses according to a Prouhet--Thue--Morse sequence
\cite{pezeshki2008}. Dang \emph{et al.} coordinated complementary
waveforms for range-sidelobe suppression \cite{dang2011}. Tang \emph{et
al.} extended Doppler-resilient complete complementary codes to MIMO
radar \cite{tang2014}, and Wu \emph{et al.} used Golay complementary
codes for range--Doppler sidelobe suppression \cite{wu2020}.
Zhou \emph{et al.} studied Doppler-resilient waveform design for
integrated MIMO radar--communication systems \cite{zhou2023}.
At the physical waveform level, Berggren and Popovi\'c addressed AF
shaping for DFT-s-OFDM ISAC signals \cite{berggren2026}, while Kao
\emph{et al.} combined complete complementary codes with
zero-correlation-zone sequence sets for MIMO radar \cite{kao2026}.

The AF framework also raises fundamental limit questions. Ding \emph{et al.}
first derived an AF lower bound for sequence sets \cite{ding2013}.
Ye \emph{et al.} used the zero-delay auto-AF property of unimodular
sequences to improve this bound and introduced Doppler-resilient sequence
sets (DRSSs) \cite{ye2022}. They further formulated low-ambiguity-zone
(LAZ) and zero-ambiguity-zone (ZAZ) designs and derived corresponding
theoretical bounds. This formulation is important because, in many
practical ISAC scenarios, the Doppler interval requiring control is
considerably smaller than the full delay--Doppler domain. Meng \emph{et al.}
then used Levenshtein weighting to derive a tighter aperiodic AF bound
and established its asymptotic achievability using Zadoff--Chu sequences
\cite{meng2025}.

Building on complementary sequences and DRSSs, Shen \emph{et al.}
introduced Doppler-resilient complementary sequence sets (DRCSSs)
\cite{shen2025}. A Doppler-resilient complementary sequence (DRCS)
consists of \(M\) constituent sequences of length \(N\), and its AF is
defined as the sum of the AFs of these sequences. A DRCSS contains
\(K\) ordered DRCSs, where \(K\) is the set size, \(M\) is the flock size,
and \(N\) is the sequence length. The complementary summation allows
sidelobe cancellation across the \(M\) sequences and can therefore yield
lower AF magnitudes than a single-sequence design \cite{shen2025,shen2026}.
Both periodic and aperiodic AFs are relevant because they model circular
and finite observation windows, respectively.
For a prescribed LAZ, the maximum AF magnitude in the zone is denoted
by \(\theta_{\max}\) in the periodic case and
\(\widehat{\theta}_{\max}\) in the aperiodic case. Shen \emph{et al.}
derived periodic, aperiodic, and odd-periodic AF bounds for DRCSSs
and constructed optimal or asymptotically optimal sets from orthogonal
matrices, cyclic Florentine rectangles, and difference sets \cite{shen2025}.

Several later works enlarged the DRCSS parameter space. Shen \emph{et al.}
studied the periodic case, established a general construction framework
based on one-coincidence frequency-hopping sequence sets, and used almost
difference sets and repeated Z-complementary code sets to obtain
asymptotically optimal and near-optimal periodic DRCSSs \cite{shen2026}.
For the aperiodic case, Wang \emph{et al.} introduced a weight-vector
method to derive a tighter AF bound and combined quasi-Florentine
rectangles with Butson-type Hadamard matrices to construct asymptotically
optimal DRCSSs \cite{wangtight2025}. Wang \emph{et al.} then generalized
quasi-Florentine rectangles and obtained another family of asymptotically
optimal aperiodic DRCSSs \cite{wang2026quasi}. Liu \emph{et al.}
constructed five aperiodic DRCSS families from trace functions over finite
fields and column-orthogonal complex matrices, and proved PAPR upper
bounds for three of them \cite{liu2026five}. Wang \emph{et al.}
constructed ZAZ-DRCSSs with flexibly specified flock sizes using
orthogonal matrices and mapping sets, and further ZAZ-DRCSSs from
additive and multiplicative characters over finite fields \cite{wang2026}.

LAZ designs for non-complementary sequence sets also provide useful
related techniques. Tian \emph{et al.} used perfect nonlinear functions
and Fourier matrices to construct asymptotically optimal ZAZ/LAZ
sequence sets \cite{tian2025}. Wang \emph{et al.} employed cubic phase
sequences to obtain asymptotically optimal LAZ sequence sets and extended
the construction to non-prime lengths \cite{wang2025spl}.
Wang \emph{et al.} introduced locally perfect nonlinear functions and
interleaving, and constructed three classes of LAZ sequence sets
\cite{wanglaz2026}. Yang \emph{et al.} derived new locally perfect
nonlinear functions and obtained three LAZ sequence sets with flexible
parameters \cite{yang2026}. Gu \emph{et al.} developed oversampled LAZ
sequences for channel estimation over doubly selective channels
\cite{gu2025}. Kim \emph{et al.} proposed polyphase sequences with
flexible ZAZ configurations \cite{kim2026}, and Wang \emph{et al.}
extended the ZAZ framework to two rectangular regions for multi-mode
ISAC \cite{wangdual2026}. These constructions control the AFs of
individual sequence sets rather than the complementary sum over multiple
sequences, and therefore do not directly provide DRCSSs.

Despite this progress, constructions specifically designed for
LAZ/ZAZ-DRCSSs remain relatively scarce, and the available DRCSS
results are still largely separated by the AF case. Shen \emph{et al.}
developed periodic constructions \cite{shen2026}; Wang \emph{et al.}
developed tighter-bound and generalized quasi-Florentine constructions
for aperiodic AFs \cite{wangtight2025,wang2026quasi}; Liu \emph{et al.}
constructed five aperiodic families \cite{liu2026five}; and Wang \emph{et al.}
focused on ZAZ-DRCSSs \cite{wang2026}. Although \cite{shen2025}
provides bounds for periodic, aperiodic, and odd-periodic AFs, later
parameter expansions have largely followed one case. Moreover, the
additional LAZ/ZAZ results reviewed above mostly concern
non-complementary sequence sets and do not directly yield DRCSSs.
Periodic and aperiodic AFs use different summation rules and lower
bounds; hence, optimality in one case does not automatically imply the
same LAZ width or finite-size performance in the other.
Consequently, explicit LAZ-DRCSS families that provide a common
treatment of both cases with flexible parameter tradeoffs remain
limited. Different applications may also prioritize set size, flock
size, sequence length, and zone widths
differently. These observations motivate a parallel treatment of the two
cases and a wider range of parameter tradeoffs.

The main contributions of this paper are summarized as follows.
\begin{itemize}[leftmargin=*,label=\textbullet]
\item We construct four LAZ-DRCSS families based on linear,
quadratic, binomial, and fractional linear functions, respectively.
\item For each family, we determine the set size, flock size, sequence
length, LAZ widths, and maximum periodic and aperiodic ambiguity
magnitudes.
\item We prove that all four families are asymptotically optimal for
both periodic and aperiodic AFs under suitable parameter choices.
\item We compare the proposed parameter sets with known periodic,
aperiodic, LAZ, and ZAZ-DRCSSs. To the best of our knowledge,
these parameter sets are new and provide different tradeoffs among
set size, flock size, sequence length, and zone widths.
\end{itemize}
Table~\ref{tab:parameters} summarizes the comparison. Construction
details and asymptotic analyses are presented in Section~III.

For a direct comparison, we use the same \(q\) (and \(p=N\) for
the first construction) under the asymptotic conditions in the
corollaries. Compared with \cite[Cor.~3]{shen2025}, the first
construction keeps \(M=N=Z_y=\theta_{\max}=p\) and increases
\(K\) from \(p-1\) to \((p-1)\lfloor p/h_p\rfloor\), but reduces
\(Z_x\) from \(p\) to \(h_p\). Compared with
\cite[Thm.~4]{liu2026five}, the second construction keeps
\(M=N=Z_y=\theta_{\max}=q\) and increases \(K\) from
\(q+1\) to \(qL_p\), but reduces \(Z_x\) from \(q\) to \(h_p\).
Compared with \cite[Thm.~5]{liu2026five}, the third
construction keeps \(M=q\), \(N=Z_y=q-1\), and
\(\theta_{\max}=q\) and increases \(K\) from \(q+1\) to
\(q(q-1)/z\), but reduces \(Z_x\) from \(q-1\) to \(z\).
Compared with \cite[Thm.~6]{liu2026five}, the fourth
construction increases \(K\) from \(q-1\) to \((q-1)^2/z\)
while \(M\) and \(\theta_{\max}\) increase by one,
\(N\) and \(Z_y\) decrease by two, and \(Z_x\) changes from
\(q+1\) to \(z\). Thus, the main advantage is a substantially
larger \(K\) under comparable asymptotic \(M\), \(N\), and
\(\theta_{\max}\); the cost is a narrower LAZ. All four proposed
families admit asymptotically optimal parameter choices in both
cases, whereas the
compared families are aperiodic and \cite[Cor.~3]{shen2025} is
near-optimal.
\begin{table*}[!t]
\centering
\caption{Comparison of parameter sets for known and proposed LAZ/ZAZ-DRCSSs.}
\label{tab:parameters}
\resizebox{\textwidth}{!}{%
\begin{tabular}{@{}c l c c c c c c l l l@{}}
\toprule
Reference & Result & Set size \(K\) & Flock size \(M\) & Length \(N\) &
\(\theta_{\max}\;(\widehat{\theta}_{\max})\) &
\(Z_x\) & \(Z_y\) & Optimality & Type & Constraints\\
\midrule
\cite{shen2025} & Corollary 3 & \(p_1-1\) & \(N\) & \(N\) & \(N\) &
\(N\) & \(N\) & near-optimal & aperiodic
& \makecell[l]{\(N\geq2\) is an integer,\\
\(p_1\) is the smallest prime factor of \(N\)}\\
\cite{shen2025} & Theorem 7 & \(p_1-1\) & \(N\) & \(N\) & \(N\) &
\(N\) & \(N\) & \makecell{asymptotically\\optimal} & periodic
& \makecell[l]{\(N\geq2\) is an integer,\\
\(p_1\) is the smallest prime factor of \(N\)}\\
\cite{shen2025} & Corollary 4 & \(K\) & \(M\) & \(N\) &
\(\sqrt{\dfrac{NM(N-M)}{N-1}}\) & \(N\) &
\(\left\lfloor N/K\right\rfloor\) &
\makecell{asymptotically\\optimal} & periodic
& \makecell[l]{\(1\leq K\leq N\) is an integer,\\
\(N=2^n-1\) is prime,\\
an \((N,M,\lambda)\)-DS exists}\\
\addlinespace
\cite{shen2026} & Corollary 1 & \(2^m-2\) & \(2^m-1\) & \(2^m-1\) &
\(2^m-1\) & \(2^m-1\) & \(2^m-1\) &
\makecell{asymptotically\\optimal} & periodic
& \(m\geq2\) is an integer\\
\cite{shen2026} & Corollary 1 & \(p^m\) & \(p^m\) & \(p^m-1\) &
\(p^m\) & \(p^m-1\) & \(p^m-1\) &
\makecell{asymptotically\\optimal} & periodic
& \makecell[l]{\(p\) is prime,\\ \(m\geq2\) is an integer}\\
\cite{shen2026} & Corollary 1 & \(p\) & \(p^m\) &
\(p^m-p^{m-1}\) & \(p^m\) &
\(p^m-p^{m-1}\) & \(p^m-p^{m-1}\) &
\makecell{asymptotically\\optimal} & periodic
& \makecell[l]{\(p\) is prime,\\ \(m\geq1\) is an integer}\\
\cite{shen2026} & Corollary 2 & \(\dfrac{p^m(p^m-1)}{e}\) & \(p^m\) & \(e\) &
\(p^m\) & \(e\) & \(e\) & near-optimal & periodic
& \makecell[l]{\(p\) is prime,\\
\((p^m-1)/e\in\{2,3\}\)}\\
\cite{shen2026} & Corollary 2 & \(p_1(p_1-1)\) & \(\prod_{i=1}^{k}p_i\) &
\(\prod_{i=2}^{k}p_i\) & \(\prod_{i=1}^{k}p_i\) &
\(\prod_{i=2}^{k}p_i\) & \(\prod_{i=2}^{k}p_i\) &
near-optimal & periodic
& \makecell[l]{Each \(p_i\) is prime,\\ \(p_1\in\{2,3\}\)}\\
\cite{shen2026} & Corollary 2 & \((p-1)(q^2+p)\) & \(pq\) & \(p\) &
\(pq\) & \(p\) & \(p\) & near-optimal & periodic
& \makecell[l]{\(p,q\) are primes,\\
\((p,q)\in\{(2,2),(2,3),(3,3)\}\)}\\
\cite{shen2026} & Theorem 2 & \(p_1-1\) & \(N-1\) & \(N\) & \(N\) &
\(N\) & \(N\) & \makecell{asymptotically\\optimal} & periodic
& \makecell[l]{\(N\geq2\) is an integer,\\
\(p_1\) is the smallest prime factor of \(N\)}\\
\cite{shen2026} & Theorem 3 & \(K\) & \(\dfrac{p-1}{2}\) & \(p\) &
\(\dfrac{p+\sqrt p}{2}\) & \(p\) & \(\left\lfloor p/K\right\rfloor\) &
\makecell{asymptotically\\optimal} & periodic
& \makecell[l]{\(1\leq K\leq p\) is an integer,\\
\(p\equiv1\pmod4\) is prime}\\
\cite{shen2026} & Corollary 3 & \(1\) & \(\dfrac{p-1}{2}\) & \(p-1\) &
\(\dfrac{p-1}{\sqrt2}\) & \(p-1\) & \(p-1\) &
near-optimal & periodic
& \(p\equiv3\pmod4\) is prime\\
\cite{shen2026} & Corollary 3 & \(1\) & \(\dfrac{p-1}{2}\) & \(p-1\) &
\(p-1\) & \(p-1\) & \(p-1\) &
near-optimal & periodic
& \(p\equiv1\pmod4\) is prime\\
\addlinespace
\cite{wangtight2025} & Theorem 5 & \(F_{Q,1}(N)\) & \(N\) & \(N-1\) & \(N\) &
\(N-1\) & \(N-1\) & \makecell{asymptotically\\optimal} & aperiodic
& \makecell[l]{\(N\geq2\) and \(2\leq r\leq N\)\\
are integers}\\
\cite{wangtight2025} & Corollary 9 & \(F(N)\) & \(N\) & \(N\) & \(N\) &
\(N\) & \(N\) & \makecell{asymptotically\\optimal} & aperiodic
& \makecell[l]{\(N\geq2\) and \(2\leq r\leq N\)\\
are integers}\\
\addlinespace
\cite{wang2026quasi} & Theorem 4 & \(F_{Q,N-L}(N)\) & \(N\) & \(L\) & \(N\) &
\(L\) & \(L\) & \makecell{asymptotically\\optimal} & aperiodic
& \makecell[l]{\(N\geq2\), \(2\leq r\leq N\),\\
and \(2\leq L\leq N\) are integers}\\
 \addlinespace
 \cite{liu2026five} & Theorem 4 & \(q+1\) & \(q\) & \(q\) & \(q\) &
 \(q\) & \(q\) & \makecell{asymptotically\\optimal} & aperiodic
 & \(q=p^m>2\)\\
 \cite{liu2026five} & Theorem 5 & \(q+1\) & \(q\) & \(q-1\) & \(q\) &
 \(q-1\) & \(q-1\) & \makecell{asymptotically\\optimal} & aperiodic
 & \(q=p^m>3\)\\
 \cite{liu2026five} & Theorem 6 & \(q-1\) & \(q\) & \(q+1\) & \(q\) &
 \(q+1\) & \(q+1\) & \makecell{asymptotically\\optimal} & aperiodic
 & \(q=p^m>3\)\\
 \cite{liu2026five} & Theorem 7 & \(q-1\) & \(q-1\) & \(q\) & \(q-1\) &
 \(q\) & \(q\) & \makecell{asymptotically\\optimal} & aperiodic
 & \(q=p^m>3\)\\
 \cite{liu2026five} & Theorem 8 & \(q-1\) & \(q-1\) & \(q-1\) & \(q-1\) &
 \(q-1\) & \(q-1\) & \makecell{asymptotically\\optimal} & aperiodic
 & \(q=p^m>4\)\\
\addlinespace
This paper & \makecell[l]{Thm.~\ref{thm:theta},\\Cor.~\ref{cor:asymptotic}}
& \((p-1)\left\lfloor p/h\right\rfloor\) & \(p\) & \(p\) &
$p$ & \(h\) & \(p\) &
\makecell{asymptotically\\optimal} & periodic/aperiodic
& \makecell[l]{\(p\) is an odd prime,\\
\(1\leq h\leq p/2\) is an integer,\\
(aperiodic: \(h=o(p)\))}\\
This paper & \makecell[l]{Thm.~\ref{thm:quadratic},\\Cor.~\ref{cor:quadratic}}
& \(qL\) & \(q\) & \(q\) & $q$ &
\(h\) & \(q\) & \makecell{asymptotically\\optimal} & periodic/aperiodic
& \makecell[l]{\(q=p^m\),  \(p\geq5\) is prime, \(m\geq1\),\\
\(2\leq h\leq(p-1)/2\) is an integer,\\
\(L=\left\lfloor(p-1)/(2h-1)\right\rfloor\),\\
(aperiodic: \(h=o(q)\), automatic for \(m\geq2\))}\\
This paper & \makecell[l]{Thm.~\ref{thm:coset},\\Cor.~\ref{cor:binomial}}
& \(\dfrac{q(q-1)}{z}\) & \(q\) & \(q-1\) & $q$ &
\(z\) & \(q-1\) & \makecell{asymptotically\\optimal} & periodic/aperiodic
& \makecell[l]{$p$ is prime, \(q=p^m>3\),  \(m>1\),\\
\(3\leq z\mid(q-1)\),\\
(aperiodic: \(z=o(q)\))}\\
This paper & \makecell[l]{Thm.~\ref{thm:projective},\\Cor.~\ref{cor:projective-asymptotic}}
& \(\dfrac{(q-1)^2}{z}\) & \(q+1\) & \(q-1\) &
$q+1$ & \(z\) & \(q-1\) &
\makecell{asymptotically\\optimal} & periodic/aperiodic
& \makecell[l]{$p$ is prime, \(q=p^m>3\),  \(m\geq1\),\\
\(3\leq z\mid(q-1)\),\\
(aperiodic: \(z=o(q)\))}\\
\bottomrule
\end{tabular}}
\par\smallskip
\parbox{0.98\textwidth}{\footnotesize
\(F(N)\), \(F_{Q,1}(N)\), and \(F_{Q,N-L}(N)\) denote the maximum
numbers of rows of Florentine, quasi-Florentine, and generalized
quasi-Florentine rectangles with \(N\), \(N-1\), and \(L\) columns,
respectively. DS: difference set.
}
\end{table*}

The rest of this paper is organized as follows. Section~II introduces the
AF notation and the periodic and aperiodic lower bounds. Section~III develops
the four constructions, establishes their exact LAZ parameters, and analyzes
their asymptotic optimality.
\section{Preliminaries}
In this section, we present the basic notation and key concepts employed throughout this paper.
\begin{enumerate}
\item[$\bullet$] $\mathbb Z_N$: the residue class ring modulo $N$;
\item[$\bullet$] $q$: $q=p^m$ for a prime $p$ and a positive integer $m$;
\item[$\bullet$] $\mathbb F_q$: the finite field with $q$ elements;
\item[$\bullet$] $\mathbb P^1(\Fq)$: the projective line over $\Fq$,
identified with $\Fq\cup\{\infty\}$;
\item[$\bullet$] $\mathbb F_q^*$: the multiplicative group of $\mathbb F_q$;
\item[$\bullet$]  $\beta$: a primitive element of $\mathbb F_q^*$;
\item[$\bullet$] $(\cdot)^*$: the complex conjugate;
\item[$\bullet$] $\lceil z\rceil$: the smallest integer greater than or equal to $z$;
\item[$\bullet$] $\lfloor z\rfloor$: the greatest integer that does not exceed $z$;
\item[$\bullet$] $\omega_N$: a primitive $N$-th complex root of unity;
\item[$\bullet$] $o(\cdot)$: $z=o(q)$ if $\lim_{q\to\infty}\frac{z}{q}=0$.
\end{enumerate}
\subsection{Ambiguity Function}
Let \(\mathbf u=(u(0),u(1),\ldots,u(N-1))\) and
\(\mathbf v=(v(0),v(1),\ldots,v(N-1))\) be two complex unimodular
sequences of length \(N\) and period \(N\).
Throughout, the delay \(\tau\) and Doppler shift \(\nu\) are integers.
Their aperiodic cross-ambiguity function, evaluated at a time shift
\(\tau\) and
a Doppler shift $\nu$, is defined as follows:
\begin{equation*}
\widehat{AF}_{\mathbf u,\mathbf v}(\tau,\nu)
=
\begin{cases}
\displaystyle
\sum_{t=0}^{N-1-\tau}
u(t)v(t+\tau)^{*}\omega_N^{t \nu},
& 0\le\tau\le N-1,\\
\displaystyle
\sum_{t=-\tau}^{N-1}
u(t)v(t+\tau)^{*}\omega_N^{t \nu},
& 1-N\le\tau<0,\\
0, & |\tau|\ge N.
\end{cases}
\end{equation*}
When \(\mathbf u=\mathbf v\), the function
\(\widehat{AF}_{\mathbf u,\mathbf v}(\tau,\nu)\)
is called the aperiodic auto-ambiguity function and is denoted by
\(\widehat{AF}_{\mathbf u}(\tau,\nu)\). In addition, if the
summation variable is interpreted modulo \(N\), equivalently, if
\(t+\tau\) is evaluated modulo \(N\), then the aperiodic
cross-ambiguity function reduces to the periodic cross-ambiguity
function, which is defined as follows:
\begin{equation*}
AF_{\mathbf u,\mathbf v}(\tau,\nu)
=\sum_{t=0}^{N-1}u(t)v^{*}(t+\tau)\omega_N^{\nu t},
\end{equation*}
where all indices are modulo \(N\) and \(\omega_N=e^{2\pi\ii/N}\). 
For \(\mathbf u=\mathbf v\), the function
\(AF_{\mathbf u,\mathbf v}(\tau,\nu)\)
is called the periodic auto-ambiguity function and is denoted by
\(AF_{\mathbf u}(\tau,\nu)\).

\subsection{Doppler Resilient Complementary Sequence Set}
Let
\(\mathcal C=\{\mathbf C^0,\mathbf C^1,\ldots,\mathbf C^{K-1}\}\)
be a DRCSS with \(K\) DRCSs. For each \(k=0,\ldots,K-1\), the
DRCS \(\mathbf C^k\) comprises \(M\) sequences of length \(N\):
\[
\mathbf C^k
=
\{\mathbf c_0^k,\mathbf c_1^k,\ldots,\mathbf c_{M-1}^k\}.
\]
The \(i\)-th sequence is given by
\[
\mathbf c_i^k
=
\bigl(c_i^k(0),c_i^k(1),\ldots,c_i^k(N-1)\bigr),
\qquad 0\le i\le M-1.
\]
Equivalently, each \(\mathbf C^k\) may be arranged as an \(M\times N\)
matrix, with one constituent sequence in each row:
\begin{align*}
\mathbf C^k
&=
\begin{bmatrix}
\mathbf c_0^k\\
\mathbf c_1^k\\
\vdots\\
\mathbf c_{M-1}^k
\end{bmatrix}\\
&=
\begin{bmatrix}
c_0^k(0) & c_0^k(1) & \cdots & c_0^k(N-1)\\
c_1^k(0) & c_1^k(1) & \cdots & c_1^k(N-1)\\
\vdots   & \vdots   & \ddots & \vdots\\
c_{M-1}^k(0) & c_{M-1}^k(1) & \cdots
& c_{M-1}^k(N-1)
\end{bmatrix}.
\end{align*}
The aperiodic cross-ambiguity function associated with a pair of DRCSs,
\(\mathbf C^{k_1}\) and \(\mathbf C^{k_2}\), is formed by summing the
aperiodic cross-ambiguity functions of their constituent sequences
sharing the same index \(i\):
\begin{equation*}
\widehat{AF}_{\mathbf C^{k_1},\mathbf C^{k_2}}(\tau,\nu)
=
\sum_{i=0}^{M-1}
\widehat{AF}_{\mathbf c_i^{k_1},\mathbf c_i^{k_2}}(\tau,\nu).
\end{equation*}
For \(k_1=k_2\), this function is referred to as the aperiodic
auto-ambiguity function and is denoted by
$
\widehat{AF}_{\mathbf C^{k_1}}(\tau,\nu).
$

Using the same aggregation over the constituent sequences, we define
the periodic cross-ambiguity function between \(\mathbf C^{k_1}\) and
\(\mathbf C^{k_2}\) as
\begin{equation*}
AF_{\mathbf C^{k_1},\mathbf C^{k_2}}(\tau,\nu)
=
\sum_{i=0}^{M-1}
AF_{\mathbf c_i^{k_1},\mathbf c_i^{k_2}}(\tau,\nu).
\end{equation*}
When \(k_1=k_2\), its periodic counterpart is the periodic
auto-ambiguity function, written as
$
AF_{\mathbf C^{k_1}}(\tau,\nu).
$

As is well known, for \(0<\tau<N\), the aperiodic ambiguity magnitude
satisfies
\[
\left|
\widehat{AF}_{\mathbf C^{k_1},\mathbf C^{k_2}}(-\tau,\nu)
\right|
=
\left|
\widehat{AF}_{\mathbf C^{k_2},\mathbf C^{k_1}}(\tau,-\nu)
\right|.
\]
The periodic ambiguity function preserves this relation. Consequently,
if both orderings of every DRCS pair are included and the Doppler region
is symmetric about \(\nu=0\), restricting the delay search to
nonnegative values leaves the maximum ambiguity magnitude unchanged.

Consider a DRCSS together with a low ambiguity zone (LAZ)
\(\Pi\subseteq\bigl((-N,N)\times(-N,N)\bigr)\cap\mathbb Z^2\).
the maximum aperiodic ambiguity magnitude of the DRCSS
\(\mathcal C\) is
$
\widehat{\theta}_{\max}=\max\{\widehat{\theta}_{a},\widehat{\theta}_{c}\},
$
where \(\widehat{\theta}_{a}\) and \(\widehat{\theta}_{c}\) denote,
respectively, the maximum aperiodic auto-ambiguity magnitude and
the maximum aperiodic cross-ambiguity magnitude. These quantities
are defined by
\begin{align*}
\widehat{\theta}_{a}
&=
\max_{\substack{
0\le k\le K-1\\
(\tau,\nu)\in\Pi\setminus\{(0,0)\}
}}
\left|
\widehat{AF}_{\mathbf C^{k}}(\tau,\nu)
\right|,\\
\widehat{\theta}_{c}
&=
\max_{\substack{
0\le k_1,k_2\le K-1\\
k_1\ne k_2\\
(\tau,\nu)\in\Pi
}}
\left|
\widehat{AF}_{\mathbf C^{k_1},\mathbf C^{k_2}}(\tau,\nu)
\right|.
\end{align*}

The notation
\(\bigl(K,M,N,\widehat{\theta}_{\max},\Pi\bigr)\text{-LAZ-DRCSS}\)
is used for a DRCSS whose maximum aperiodic ambiguity magnitude
over the LAZ \(\Pi\) is \(\widehat{\theta}_{\max}\). If
\(\Pi=(-N,N)\times(-N,N)\), the parameter tuple is abbreviated as
$
\bigl(K,M,N,\widehat{\theta}_{\max}\bigr)\text{-DRCSS}.
$
In particular, when \(M=1\), the DRCSS degenerates into an
aperiodic DRSS \cite{ye2022}, which is denoted by
$
\bigl(K,N,\widehat{\theta}_{\max}\bigr)\text{-DRSS}.
$

Substituting the periodic ambiguity functions for their aperiodic
counterparts in the preceding definitions yields the maximum periodic
ambiguity magnitude, denoted by \(\theta_{\max}\). A DRCSS whose
maximum periodic ambiguity magnitude over the LAZ \(\Pi\) is
\(\theta_{\max}\) is called a periodic LAZ-DRCSS and is assigned the
notation
$
\bigl(K,M,N,\theta_{\max},\Pi\bigr)\text{-LAZ-DRCSS}.
$
In the case \(M=1\), this periodic LAZ-DRCSS reduces to a periodic
LAZ-DRSS, whose notation is
$
\bigl(K,N,\theta_{\max},\Pi\bigr)\text{-LAZ-DRSS}.
$

The following bounds are given in \cite{shen2025}.
\begin{lemma}
For a periodic LAZ-DRCSS with $\Pi=(-Z_x,Z_x)\times(-Z_y,Z_y)$ and \(1\leq Z_x,Z_y\leq N\),
assume \(KZ_x>1\) and \(KZ_xZ_y\geq MN\). Then
\begin{equation}\label{eq:periodic-bound}
\theta_{\max}\geq\theta_{\opt}
=\frac{MN}{\sqrt{Z_y}}
\sqrt{
\frac{\frac{KZ_xZ_y}{MN}-1}{KZ_x-1}}.
\end{equation}
For an aperiodic LAZ-DRCSS with the same ranges,
assume \(KZ_x>1\) and \(KZ_xZ_y\geq M(N+Z_x-1)\). Then
\begin{equation}
\widehat{\theta}_{\max}\geq\widehat{\theta}_{\opt}
=\frac{MN}{\sqrt{Z_y}}
\sqrt{
\frac{\frac{KZ_xZ_y}{M(N+Z_x-1)}-1}{KZ_x-1}}.
\label{eq:aperiodic-bound}
\end{equation}
\end{lemma}

For the aperiodic case, we introduce the optimality factor
\[
\widehat{\rho}
=
\frac{\widehat{\theta}_{\max}}{\widehat{\theta}_{\opt}}.
\]
It always satisfies \(\widehat{\rho}\ge 1\). A LAZ-DRCSS is optimal when
\(\widehat{\rho}=1\) and near-optimal when \(1<\widehat{\rho}\le 2\). If
$
\lim_{N\to\infty}\widehat{\rho}=1,
$
it is asymptotically optimal, whereas
$
1<\lim_{N\to\infty}\widehat{\rho}\le 2
$
corresponds to the asymptotically near-optimal case.

The periodic counterpart is characterized by
$$
\rho=\frac{\theta_{\max}}{\theta_{\mathrm{opt}}},
$$
for which \(\rho\ge 1\) also holds. The four cases are determined
analogously: \(\rho=1\) corresponds to the optimal case,
\(1<\rho\le 2\) to the near-optimal case, and
\[
\lim_{N\to\infty}\rho=1,
\qquad
1<\lim_{N\to\infty}\rho\le 2
\]
to the asymptotically optimal and asymptotically near-optimal cases,
respectively.
\section{Constructions of DRCSs}

\subsection{The first construction}
For \(x,y\in\Zp\), define the  distance
\begin{equation*}
\dist_p(x,y)
=\min\{(x-y)\bmod p,\,(y-x)\bmod p\}.
\end{equation*}
We call a subset \(D\subseteq\Zp\) \(h\)-separated if
\[
\dist_p(u,u')\geq h
\qquad\text{for every }u\neq u'\in D.
\]

Let \(p\) be an odd prime and \(1\leq h\leq p/2\) be an integer. Put
$
r=\left\lfloor\frac{p}{h}\right\rfloor
$
and define
\begin{equation*}
v_j=\left\lfloor
\frac{(2j+1)p}{2r}
\right\rfloor,
\qquad 0\leq j<r.
\end{equation*}
\begin{lemma}
\label{lem:packing}
The set \(D=\{v_0,\ldots,v_{r-1}\}\) is \(h\)-separated and has cardinality
\(r=\lfloor p/h\rfloor\).
\end{lemma}

\begin{proof}
For \(0\leq j<k<r\), write \(\delta=k-j\). Since
\[
v_k-v_j
=\left\lfloor\frac{(2k+1)p}{2r}\right\rfloor
-\left\lfloor\frac{(2j+1)p}{2r}\right\rfloor,
\]
we have
\[
v_k-v_j
\geq\left\lfloor\frac{\delta p}{r}\right\rfloor
\geq\left\lfloor\frac{p}{r}\right\rfloor
\geq h,
\]
where the last inequality follows from \(r=\lfloor p/h\rfloor\).
On the other hand, \(\delta\leq r-1\) gives
\[
v_k-v_j
\leq\left\lceil\frac{\delta p}{r}\right\rceil
\leq\left\lceil\frac{(r-1)p}{r}\right\rceil
=p-\left\lfloor\frac{p}{r}\right\rfloor
\leq p-h.
\]
Thus every positive difference lies in \([h,p-h]\), which is equivalent to
\(\dist_p(v_j,v_k)\geq h\). Positivity also shows that the \(v_j\) are
distinct. Since \(0\leq v_j<p\) for all \(j\), including \(v_0=0\)
when \(h=1\), we conclude that \(|D|=r\).
\end{proof}

\begin{remark}
\label{rem:packing-upper}
Every \(h\)-separated subset \(D\subseteq\mathbb Z_p\) satisfies
$
|D|\leq\left\lfloor\frac ph\right\rfloor.
$
Indeed, for each \(u\in D\), consider the arcs
\[
A_u=\{u,u+1,\ldots,u+h-1\}\subseteq\mathbb Z_p.
\]
If two such arcs intersect, the  distance between their
corresponding centers is at most \(h-1\), which contradicts the
\(h\)-separation property. Hence the arcs \(A_u\), \(u\in D\), are
pairwise disjoint. Therefore,
$
|D|h\leq p,
$
which yields the stated upper bound.
\end{remark}
We identify \(\mathbb Z_p\) with \(\mathbb F_p\).
\begin{construction}
\label{constr:main}
For each \(a\in\Fp^{*}\), \(j\in\{0,\ldots,r-1\}\), and
\(\ell\in\Fp\), define a length-\(p\) sequence
\begin{equation}
c_{a,j,\ell}(t)
=\omega_p^{\ell a(t+v_j)},
\qquad t\in\mathbb F_p.
\label{eq:sequence}
\end{equation}
Let
\begin{equation*}
\mathbf C_{a,j}
=\left(c_{a,j,0},c_{a,j,1},\ldots,c_{a,j,p-1}\right)
\end{equation*}
be the corresponding ordered DRCS, and let
\begin{equation*}
\mathcal C
=\left\{\mathbf C_{a,j}:
a\in\mathbb F_p^*,\ 0\leq j<r\right\}.
\end{equation*}
Choose
$
\Pi=(-h,h)\times(-p,p).
$
\end{construction}

The ordered DRCSs are distinct. Indeed, if
\(\mathbf C_{a,j}=\mathbf C_{a',j'}\), comparison of the row
\(\ell=1\) gives \(a(t+v_j)=a'(t+v_{j'})\) for every \(t\);
hence \(a=a'\) and \(v_j=v_{j'}\). Lemma~\ref{lem:packing}
then gives \(j=j'\). Consequently,
\begin{equation*}
K=(p-1)r,\qquad
M=N=Z_y=p,\qquad
Z_x=h.
\end{equation*}

Consider the class of affine maps
\begin{equation}
\pi_{a,u}(t)=a(t+u),
\qquad a\in\mathbb F_p^*,\ u\in\mathbb F_p.
\label{eq:affine-map}
\end{equation}
For a subfamily of the affine maps in \eqref{eq:affine-map},
we impose the following condition. For any \((a,u)\) and
\((b,u')\) such that \(\pi_{a,u}\) and \(\pi_{b,u'}\) belong
to this subfamily, the equation
\[
  \pi_{b,u'}(t+\tau)=\pi_{a,u}(t)
\]
has at most one solution \(t\in\mathbb F_p\) for every admissible
delay \(|\tau|<h\), except for the trivial coincidence
\((b,u')=(a,u)\) at \(\tau=0\).

\begin{proposition}\label{prop:affine-bound}
Any subfamily of the affine maps in \eqref{eq:affine-map}
satisfying the above condition has cardinality at most
\[
  (p-1)\left\lfloor\frac{p}{h}\right\rfloor .
\]
Moreover, Construction~1 satisfies the above condition and attains this bound.
\end{proposition}

\begin{proof}
Fix \(a\in\mathbb F_p^*\). For two distinct \(u,u'\)
such that both \(\pi_{a,u}\) and \(\pi_{a,u'}\) are selected, the equality
\[
a(t+\tau+u')=a(t+u)
\]
is equivalent to \(\tau=u-u'\). If
\(\dist_p(u,u')<h\), there exists a representative
\(\tau\equiv u-u'\pmod p\) with \(|\tau|<h\), for which the
equation holds at every \(t\in\mathbb F_p\). This violates the above condition.
Hence, for each fixed \(a\), the selected values of \(u\) are
\(h\)-separated. By Remark~\ref{rem:packing-upper}, each fixed \(a\) therefore
contributes at most \(\lfloor p/h\rfloor\) maps. Since there are
\(p-1\) possible nonzero choices of \(a\), the total number of maps is bounded by
\((p-1)\lfloor p/h\rfloor\).

It remains to verify that Construction~\ref{constr:main} satisfies the
imposed condition. For \(a=b\) and \(u=u'\), the equality reduces
to \(\tau\equiv0\pmod p\), which is impossible for
\(0<|\tau|<h\). For \(a=b\) and distinct \(u,u'\) with both maps selected, the
preceding argument and Lemma~\ref{lem:packing} show that no solution
exists for \(|\tau|<h\). For \(a\ne b\), the equation
is equivalent to
\[
(a-b)t=b(\tau+u')-au.
\]
Since \(a-b\neq0\) is invertible in \(\mathbb F_p\), this equation has exactly
one solution for every \(\tau\). Therefore Construction~\ref{constr:main}
satisfies the above condition. Moreover, by Lemma~\ref{lem:packing},
it attains the stated bound.
\end{proof}
By Proposition~\ref{prop:affine-bound},
Construction~\ref{constr:main} attains the largest possible cardinality
$
K=(p-1)\left\lfloor\frac ph\right\rfloor
$
among all affine subfamilies satisfying the prescribed condition.

Define the affine map
\begin{equation*}
f_{a,j}(t)=a(t+v_j)\in\Fp.
\end{equation*}

\begin{theorem}
\label{thm:theta}
Then the DRCS set \(\mathcal C\) constructed in
Construction~\ref{constr:main} is a periodic and aperiodic
\(\bigl((p-1)\left\lfloor p/h\right\rfloor,p,p,p,\Pi\bigr)\)
-LAZ-DRCSS, where \(\Pi=(-h,h)\times(-p,p)\).
\end{theorem}

\begin{proof}
We prove the aperiodic case while the periodic case
can be proved similarly.

Consider two ordered DRCSs \(\mathbf C_{a,j}\) and \(\mathbf C_{b,k}\).
By definition of the aperiodic ambiguity function and
\eqref{eq:sequence},
\begin{align*}
&\widehat{AF}_{\mathbf C_{a,j},\mathbf C_{b,k}}(\tau,\nu)\\
&\quad=\sum_{t=0}^{p-1-\tau}\omega_p^{\nu t}
\sum_{\ell\in\Fp}
\omega_p^{\ell\left(f_{a,j}(t)-f_{b,k}(t+\tau)\right)}.
\end{align*}
By orthogonality, we have
\[
\sum_{\ell\in\Fp}
\omega_p^{\ell\left(f_{a,j}(t)-f_{b,k}(t+\tau)\right)}
=
\begin{cases}
p,&f_{a,j}(t)=f_{b,k}(t+\tau),\\
0,&f_{a,j}(t)\neq f_{b,k}(t+\tau).
\end{cases}
\]
Define the set
\begin{equation*}
\mathcal Z_{a,j}^{b,k}(\tau)
=\left\{t\in\Zp:f_{a,j}(t)=f_{b,k}(t+\tau)\right\}.
\end{equation*}
Then
\begin{equation*}
\widehat{AF}_{\mathbf C_{a,j},\mathbf C_{b,k}}(\tau,\nu)
=p\sum_{t\in\mathcal Z_{a,j}^{b,k}(\tau)\cap\{0,\ldots,p-1-\tau\}}
\omega_p^{\nu t}.
\end{equation*}

Except for the trivial auto case \(a=b\), \(j=k\), and
\(\tau=0\), Proposition~\ref{prop:affine-bound}, with
\(u=v_j\) and \(u'=v_k\), gives
\(|\mathcal Z_{a,j}^{b,k}(\tau)|\leq1\). Since
\(|\omega_p^{\nu t}|=1\), it follows that
\[
\left|\widehat{AF}_{\mathbf C_{a,j},\mathbf C_{b,k}}(\tau,\nu)\right|
\leq p|\mathcal Z_{a,j}^{b,k}(\tau)|\leq p.
\]
The remaining auto case is
\(a=b\), \(j=k\), and \(\tau=0\), for which
\[
\widehat{AF}_{\mathbf C_{a,j}}(0,\nu)
=p\sum_{t\in\mathbb F_p}\omega_p^{\nu t}
=
\begin{cases}
p^{2},&\nu=0,\\
0,&\nu\neq0.
\end{cases}
\]
The point $(\tau,\nu)=(0,0)$ is excluded from the auto-ambiguity maximum. Therefore,
\(\widehat{\theta}_{\max}\leq p\).

For equality, take \(a=1\), \(b=2\), \(j=k\), and \(\tau=0\).
By the orthogonality of characters,
\[
\begin{aligned}
\widehat{AF}_{\mathbf C_{1,j},\mathbf C_{2,j}}(0,0)
&=\sum_{\ell\in\Fp}\sum_{t=0}^{p-1}
c_{1,j,\ell}(t){c_{2,j,\ell}(t)}^*\\
&=\sum_{\ell\in\Fp}\sum_{t=0}^{p-1}
\omega_p^{-\ell(t+v_j)}=p.
\end{aligned}
\]
This point lies in \(\Pi\) and is nontrivial. Together with the
preceding upper bound, it follows that \(\widehat{\theta}_{\max}=p\).
\end{proof}

\begin{figure*}[!t]
\centering
\subfigure[Auto-AF of \(\mathbf C_{1,0}\)]{%
\includegraphics[width=0.30\linewidth]{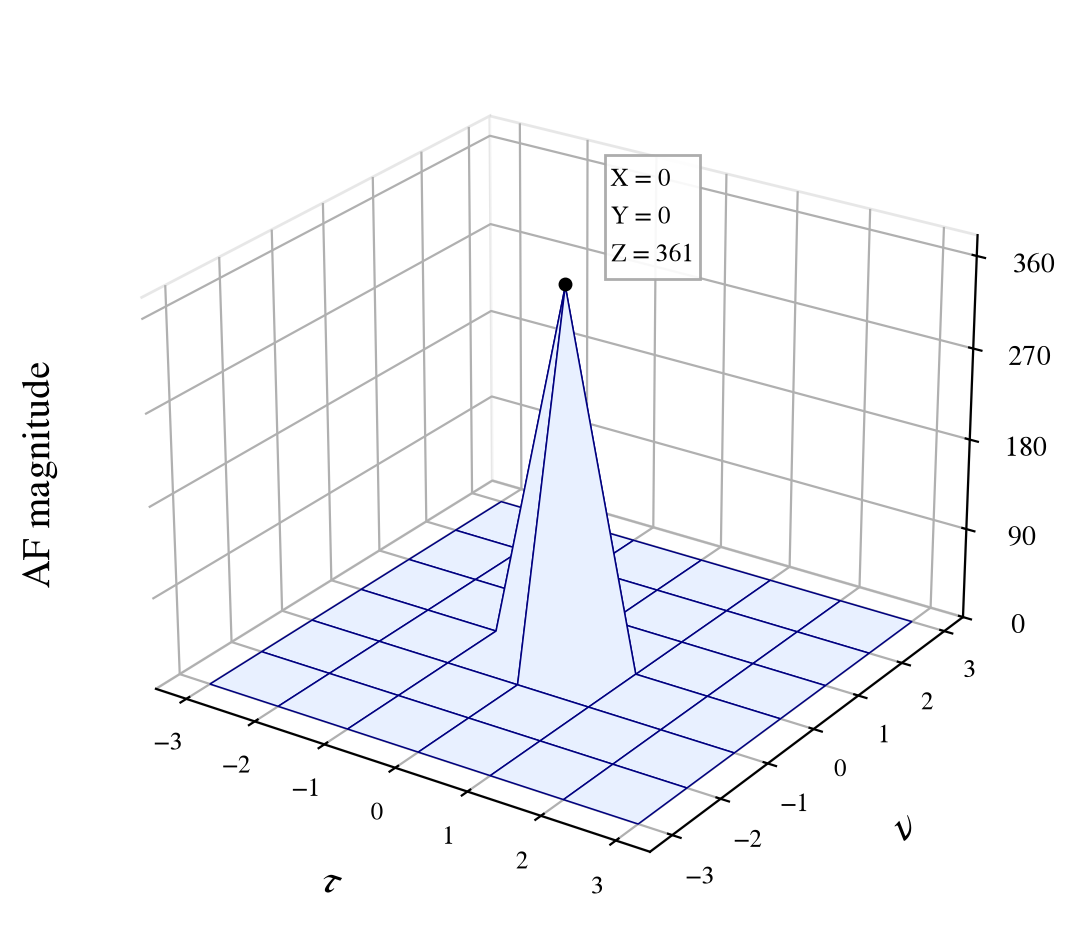}}
\hfill
\subfigure[Auto-AF of \(\mathbf C_{2,1}\)]{%
\includegraphics[width=0.30\linewidth]{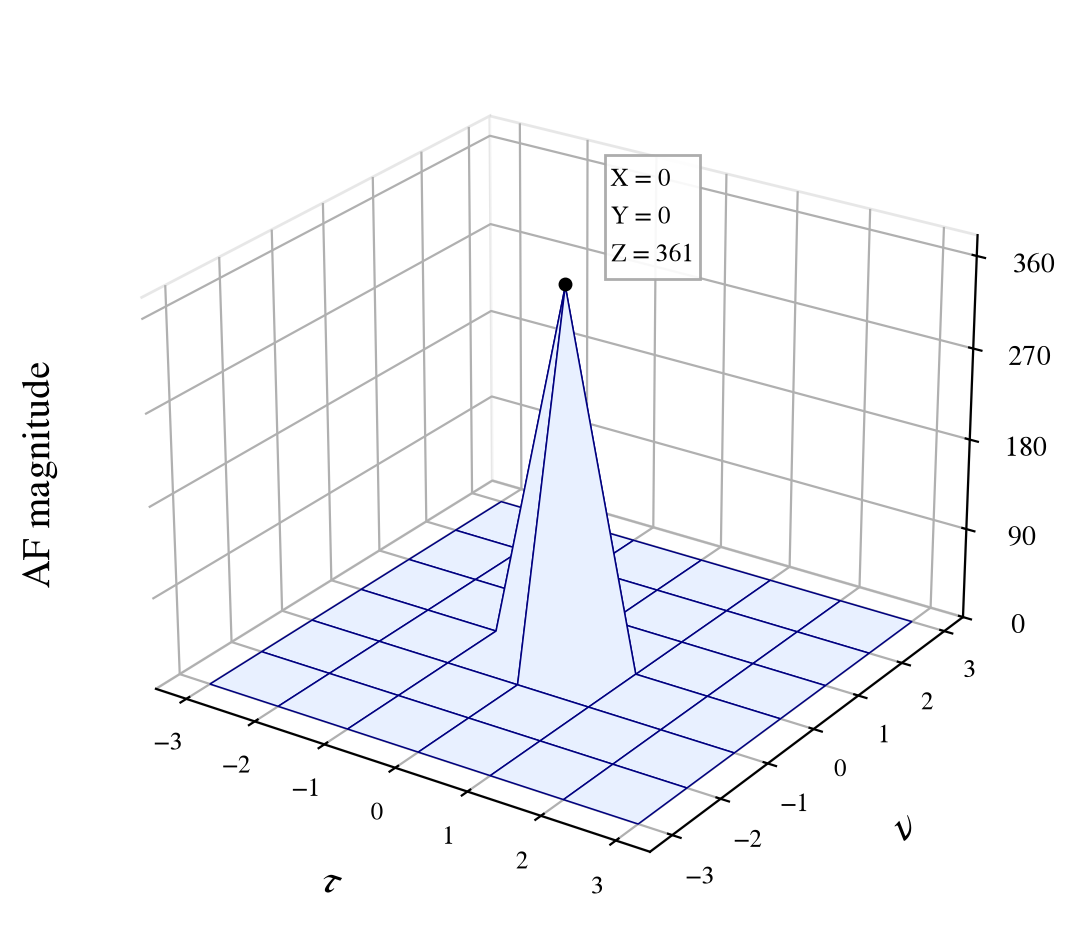}}
\hfill
\subfigure[Cross-AF of \(\mathbf C_{1,0}\) and \(\mathbf C_{2,1}\)]{%
\includegraphics[width=0.30\linewidth]{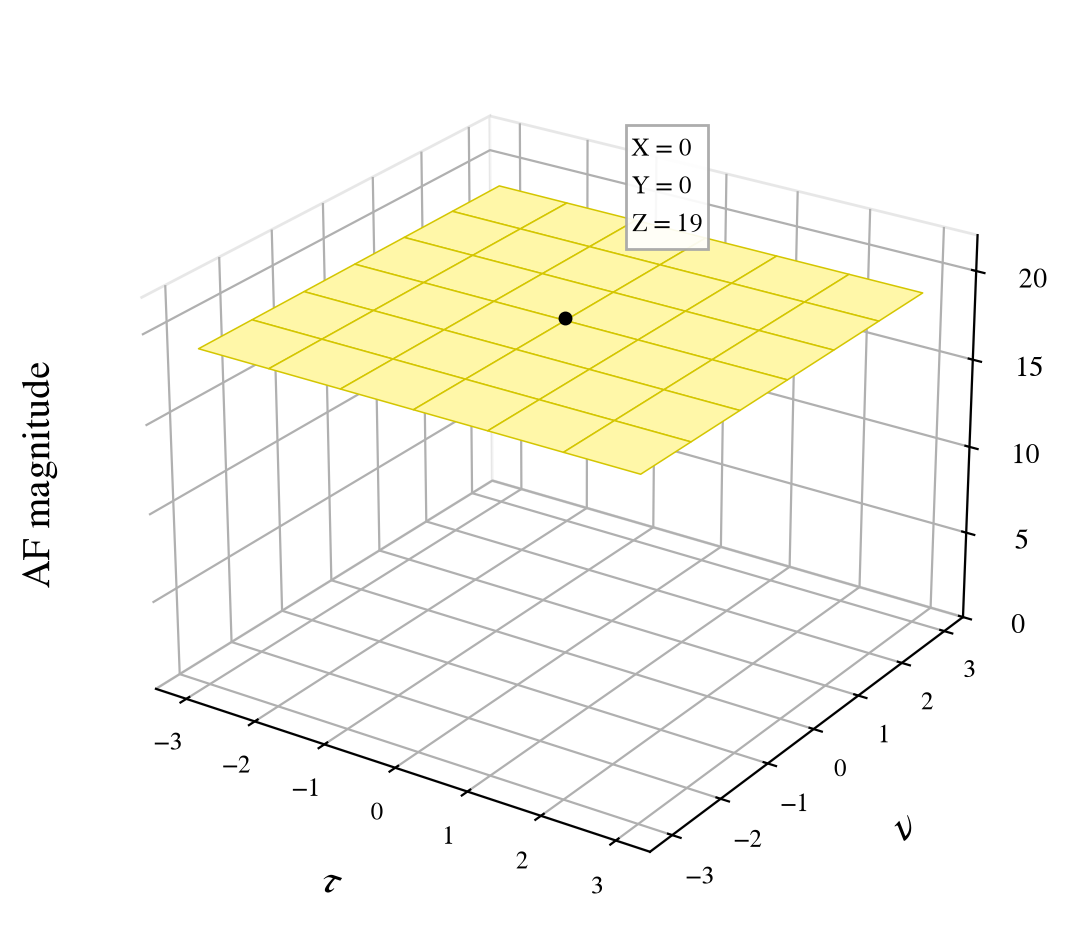}}
\caption{Periodic ambiguity functions of \(\mathbf C_{1,0}\) and \(\mathbf C_{2,1}\) in Example~\ref{ex:construction1}.}
\label{fig:construction1}
\end{figure*}

\begin{example}\label{ex:construction1}
Let \(p=19\) and \(h=5\). Then \(r=3\) and
\((v_0,v_1,v_2)=(3,9,15)\). For
\(\mathbf C_{1,0},\mathbf C_{2,1}\in\mathcal C\), the periodic
auto-AFs and the periodic cross-AF are shown in
Fig.~\ref{fig:construction1}. This parameter choice gives
\(\bigl(54,19,19,19,(-5,5)\times(-19,19)\bigr)\)-LAZ-DRCSS.
\end{example}

\begin{corollary}
\label{cor:asymptotic}
For Construction~\ref{constr:main}, the periodic and aperiodic
optimality factors satisfy, respectively,
\begin{equation}
\rho=\sqrt{\frac{Kh-1}{Kh-p}},
\label{eq:rho-exact}
\end{equation}
and
\begin{equation}
\widehat{\rho}^{\,2}
=\frac{(Kh-1)(p+h-1)}
{p(Kh-p-h+1)}.
\label{eq:hat-rho-exact}
\end{equation}
If \(p\to\infty\) with \(1\leq h\leq p/2\), then
$\rho\longrightarrow1$. Moreover, $\widehat{\rho}\longrightarrow1$ whenever $h=o(p)$.
\end{corollary}
\begin{proof}
By Theorem~\ref{thm:theta},
\(\theta_{\max}=\widehat{\theta}_{\max}=p\).
For the periodic case, substituting
\(M=N=Z_y=p\), \(Z_x=h\), and \(\theta_{\max}=p\) into
\eqref{eq:periodic-bound} yields
\begin{align*}
\theta_{\opt}
&=\frac{p^{2}}{\sqrt p}
\sqrt{
\frac{Khp/p^{2}-1}{Kh-1}}\\
&=p\sqrt{\frac{Kh-p}{Kh-1}},
\end{align*}
which gives \eqref{eq:rho-exact}.

For the aperiodic case, substituting
\(M=N=Z_y=p\), \(Z_x=h\), and
\(\widehat{\theta}_{\max}=p\) into
\eqref{eq:aperiodic-bound} gives
\begin{equation*}
\widehat{\theta}_{\opt}
=p^{3/2}
\sqrt{
\frac{Kh/(p+h-1)-1}{Kh-1}},
\end{equation*}
from which \eqref{eq:hat-rho-exact} follows.

For the periodic case, \(r=\lfloor p/h\rfloor\ge p/h-1\), and
the admissibility condition \(h\le p/2\) gives
\begin{equation*}
rh\ge p-h\ge\frac p2.
\end{equation*}
Hence \(rh\to\infty\), and therefore
\begin{equation*}
\rho^{2}
=1+\frac{p-1}{Kh-p}=1+\frac{1}{rh-\frac{p}{p-1}}\longrightarrow1.
\end{equation*}
For the aperiodic case, if \(h=o(p)\), then \(p/h\to\infty\).
Since \(r=\lfloor p/h\rfloor\), it follows that \(rh/p\to1\)
and hence \(Kh/p^{2}\to1\). Consequently,
\begin{equation*}
\frac{p+h-1}{p}\longrightarrow1,
\qquad
\frac{Kh-1}{Kh-p-h+1}\longrightarrow1.
\end{equation*}
Consequently, \(\rho\to1\) for every admissible \(h\), while
\(\widehat{\rho}\to1\) whenever \(h=o(p)\).
\end{proof}
\begin{corollary}
Let \(0<\alpha<1\), and let \(p\) be an odd prime satisfying
\(p^{\alpha}\leq(p-1)/2\). Put
\begin{align*}
h_p&=\left\lceil p^{\alpha}\right\rceil,
&K_p&=(p-1)\left\lfloor\frac{p}{h_p}\right\rfloor,\\
\Pi_p&=(-h_p,h_p)\times(-p,p).
\end{align*}
Then, as \(p\to\infty\), Construction~\ref{constr:main} is a
periodic asymptotically optimal
\(\bigl(K_p,p,p,p,\Pi_p\bigr)\)-LAZ-DRCSS.
Moreover, since \(\alpha<1\) implies \(h_p=o(p)\), it is
also aperiodic asymptotically optimal with the same parameters.
\end{corollary}

\begin{proof}
The conclusion directly follows from Theorem~\ref{thm:theta} and Corollary~\ref{cor:asymptotic}.
\end{proof}
\subsection{The second construction}
Let \(p\ge5\) be a prime, let \(q=p^{m}\), and choose an integer
\(h\) satisfying
$
2\leq h\leq\frac{p-1}{2}.
$
Put $s=2h-1$, $L=\left\lfloor\frac{p-1}{s}\right\rfloor$
and
\[
\mathcal A_p=\{s,2s,\ldots,Ls\}\subseteq\mathbb Z_q.
\]
Unlike the Construction~\ref{constr:main}, the
new family uses the function
\begin{equation*}
P_{a,b}(t)=t^2+a t+b,
\qquad a\in\mathcal A_p,\ b\in\mathbb Z_q.
\end{equation*}
Define a family
\[
\mathcal F_{\mathrm{Q}}
=\left\{
P_{a,b}:
a\in\mathcal A_p,\ b\in\mathbb Z_q
\right\}.
\]

The parameter pairs give the exact family size
\[
|\mathcal F_{\mathrm{Q}}|=qL.
\]

\begin{construction}
\label{constr:quadratic}
For each \(P\in\mathcal F_{\mathrm{Q}}\) and
\(\ell\in\mathbb Z_q\), define a length-\(q\) sequence by
\begin{equation}
c_{P,\ell}(t)
=\omega_q^{\ell P(t)},
\qquad t\in\mathbb Z_q,
\label{eq:quadratic-sequence}
\end{equation}
where the exponent is evaluated modulo \(q\). Form the ordered
DRCS
\[
\mathbf C_P
=\left(c_{P,\ell}\right)_{\ell\in\mathbb Z_q}
\]
and the family
\[
\mathcal C_{\mathrm{Q}}
=\left\{\mathbf C_P:P\in\mathcal F_{\mathrm{Q}}\right\}.
\]
Choose
\begin{equation*}
\Pi_{\mathrm{Q}}=(-h,h)\times(-q,q).
\end{equation*}
\end{construction}

The parameter pairs give
\begin{equation*}
K=qL,\qquad
M=N=Z_y=q,\qquad
Z_x=h.
\end{equation*}
\begin{lemma}
\label{lem:quadratic-collision}
For any \(a,a'\in\mathcal A_p\), \(b,b'\in\mathbb Z_q\), and
\(|\tau|<h\), the congruence
\begin{equation}
P_{a,b}(t)
\equiv
P_{a',b'}(t+\tau)
\pmod q
\label{eq:quadratic-collision-equation}
\end{equation}
has at most one solution \(t\in\mathbb Z_q\), except in the
trivial case \(a=a'\), \(b=b'\), and \(\tau=0\).
\end{lemma}

\begin{proof}
Write \(a=is\) and \(a'=js\) with
\(1\leq i,j\leq L\). Expanding
\eqref{eq:quadratic-collision-equation} gives
\begin{equation}
D_{a,a',\tau}\,t
\equiv
b'-b+\tau^2+a'\tau
\pmod q,
\label{eq:quadratic-linear-equation}
\end{equation}
where
\[
D_{a,a',\tau}=a-a'-2\tau=(i-j)s-2\tau.
\]
Since \(|i-j|\leq L-1\), the definition of \(L\) yields
\[
|a-a'|\leq(L-1)s\leq p-1-s.
\]
Together with \(|2\tau|\leq2(h-1)=s-1\), this gives
\(|D_{a,a',\tau}|<p\).
If \(D_{a,a',\tau}\equiv0\pmod p\), then it must vanish as
an integer. If \(i\neq j\), however,
\(|(i-j)s|\geq s>|2\tau|\), which is impossible. Hence
\(D_{a,a',\tau}=0\) forces \(a=a'\) and \(\tau=0\).

For every nontrivial case except \(a=a'\), \(\tau=0\), and
\(b\neq b'\), the coefficient \(D_{a,a',\tau}\) is nonzero
and has absolute value less than \(p\). Therefore
\(p\nmid D_{a,a',\tau}\), so it is a unit modulo \(q=p^m\),
and \eqref{eq:quadratic-linear-equation} has exactly one
solution. It remains to consider \(D_{a,a',\tau}=0\). Then \(a=a'\) and \(\tau=0\), so the congruence reduces to \(0\equiv b'-b\pmod q\). If \(b'\ne b\), it has no solution. If \(b'=b\), it holds for every \(t\in\mathbb Z_q\), which is precisely the trivial case excluded in the lemma. This completes the proof.
\end{proof}

\begin{theorem}
\label{thm:quadratic}
Construction~\ref{constr:quadratic} is a periodic and aperiodic
\[
\left(
qL,q,q,q,\Pi_{\mathrm{Q}}
\right)
\text{-LAZ-DRCSS}
\]
with $\Pi_{\mathrm{Q}}=(-h,h)\times (-q,q)$ and
\(\theta_{\max}=\widehat{\theta}_{\max}=q\).
\end{theorem}

\begin{proof}
We prove the aperiodic case for
\(0\le\tau<q\) while the periodic case is analogous.

Consider two ordered DRCSs \(\mathbf C_P\) and \(\mathbf C_{P'}\),
where \(P=P_{a,b}\) and \(P'=P_{a',b'}\). By the definition
of the aperiodic ambiguity function and
\eqref{eq:quadratic-sequence},
\begin{align*}
&\widehat{AF}_{\mathbf C_P,\mathbf C_{P'}}(\tau,\nu)\\[-1mm]
&\quad=\sum_{t=0}^{q-1-\tau}\omega_q^{\nu t}
\sum_{\ell\in\mathbb Z_q}
\omega_q^{\ell[P(t)-P'(t+\tau)]}.
\end{align*}
By orthogonality, the inner character sum equals \(q\) or \(0\).
Define
\[
\mathcal Z_{P,P'}(\tau)
=\left\{t\in\mathbb Z_q:
P(t)\equiv P'(t+\tau)\pmod q\right\}.
\]
Then
\[
\widehat{AF}_{\mathbf C_P,\mathbf C_{P'}}(\tau,\nu)
=q\sum_{t\in\mathcal Z_{P,P'}(\tau)
\cap\{0,\ldots,q-1-\tau\}}
\omega_q^{\nu t}.
\]
For \((\tau,\nu)\in\Pi_{\mathrm{Q}}\), we have \(|\tau|<h\).
Except for the trivial auto case \(P=P'\) and \(\tau=0\),
Lemma~\ref{lem:quadratic-collision} gives
\(|\mathcal Z_{P,P'}(\tau)|\le1\). Since
\(|\omega_q^{\nu t}|=1\), it follows that
\[
\left|\widehat{AF}_{\mathbf C_P,\mathbf C_{P'}}(\tau,\nu)\right|
\le q\left|\mathcal Z_{P,P'}(\tau)
\cap\{0,\ldots,q-1-\tau\}\right|
\le q.
\]
In the remaining auto case \(P=P'\) and \(\tau=0\),
\[
\widehat{AF}_{\mathbf C_P}(0,\nu)
=q\sum_{t\in\mathbb Z_q}\omega_q^{\nu t}
=\begin{cases}
q^2,&\nu=0,\\ 
0,&\nu\neq0.
\end{cases}
\]
Thus the origin is the only excluded point in the auto-ambiguity
function, and \(\widehat{\theta}_{\max}\le q\).
The same argument with the periodic summation range gives
\(\theta_{\max}\le q\).

For equality, take
\(P=P_{s,0}\), \(P'=P_{s,q-1-s}\), and \(\tau=1\). Then
\[
\begin{aligned}
&P_{s,0}(t)-P_{s,q-1-s}(t+1)\\[-1mm]
&\quad=t^2+s t-\left((t+1)^2+s(t+1)+q-1-s\right)\\[-1mm]
&\quad\equiv-2t\pmod q.
\end{aligned}
\]
Because \(-2\) is a unit modulo \(q\), the unique solution is
\(t=0\). Also, \(\tau=1\in(-h,h)\) since \(h\ge2\). Hence
the corresponding nontrivial cross-ambiguity has magnitude
\(q\) at \((1,0)\), in both the aperiodic and periodic cases.
Therefore \(\theta_{\max}=\widehat{\theta}_{\max}=q\).
\end{proof}

\begin{figure*}[!t]
\centering
\subfigure[Auto-AF of \(\mathbf C_{P_{7,0}}\)]{%
\includegraphics[width=0.30\linewidth]{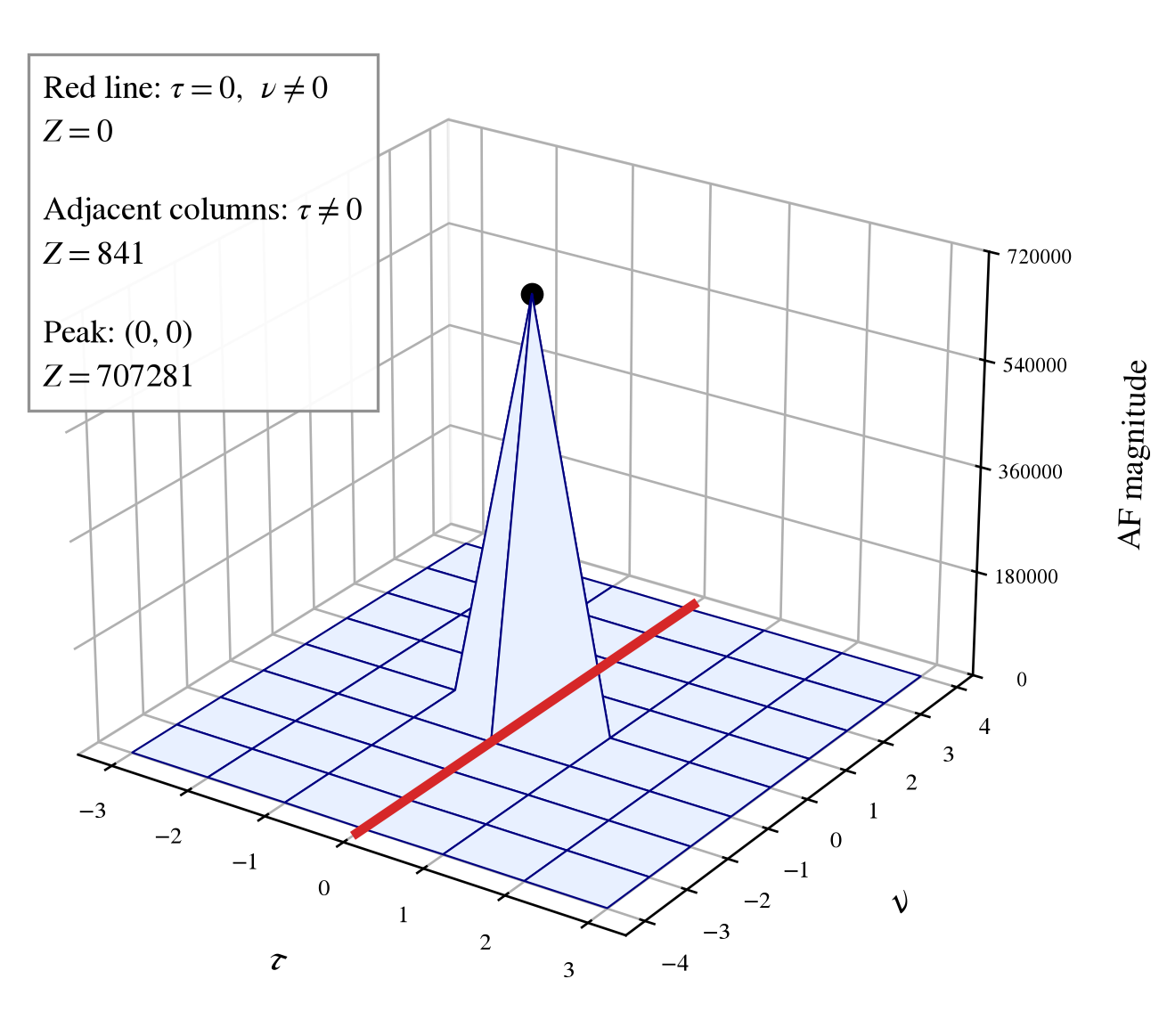}}
\hfill
\subfigure[Auto-AF of \(\mathbf C_{P_{7,833}}\)]{%
\includegraphics[width=0.30\linewidth]{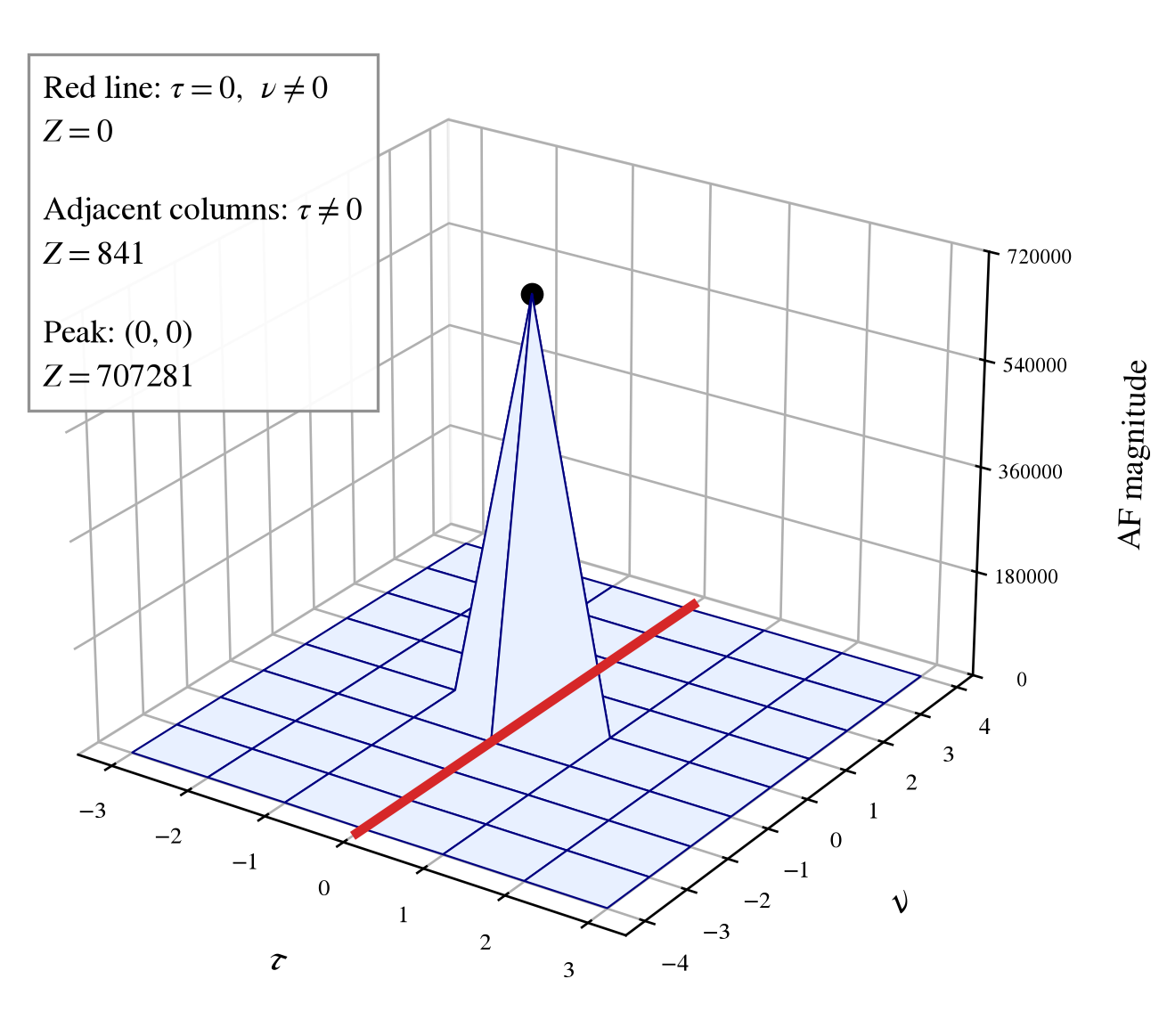}}
\hfill
\subfigure[Cross-AF of \(\mathbf C_{P_{7,0}}\) and \(\mathbf C_{P_{7,833}}\)]{%
\includegraphics[width=0.30\linewidth]{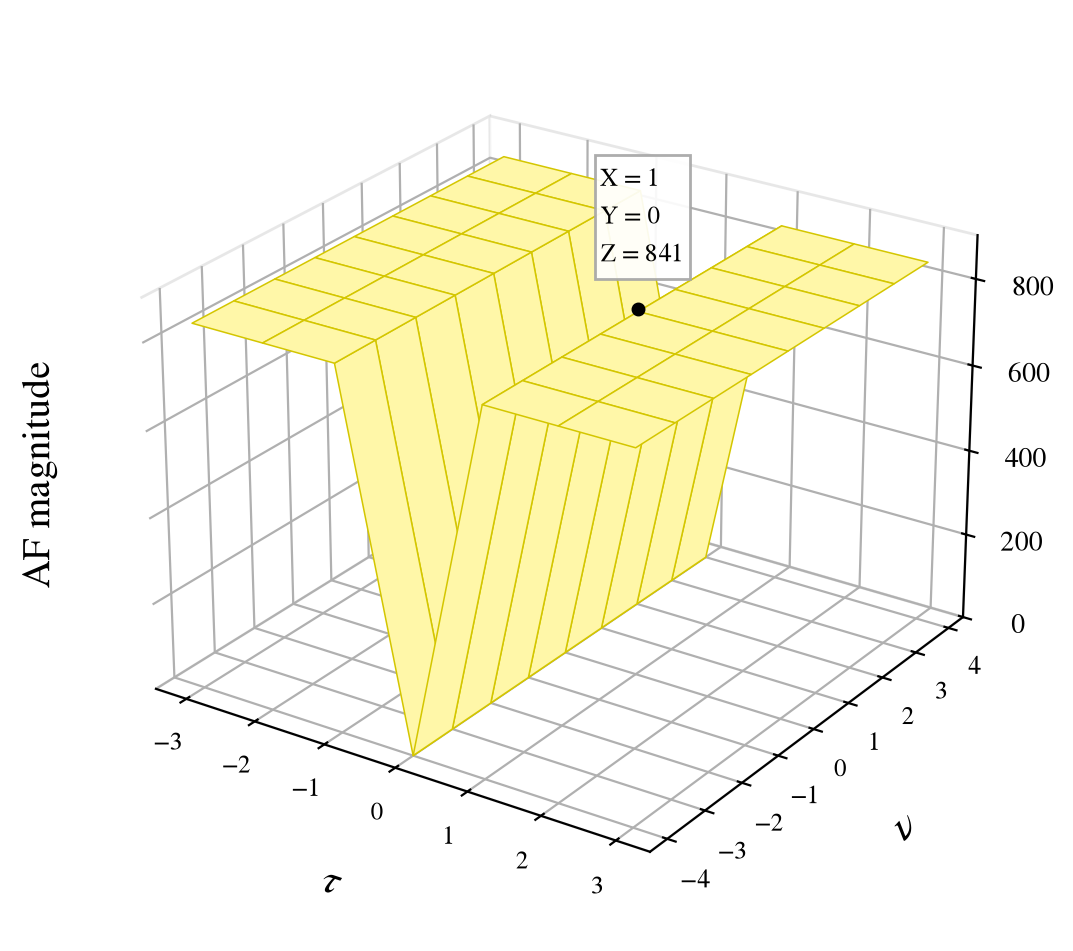}}
\caption{Periodic ambiguity functions of \(\mathbf C_{P_{7,0}}\) and \(\mathbf C_{P_{7,833}}\) in Example~\ref{ex:construction2}.}
\label{fig:construction2}
\end{figure*}

\begin{example}\label{ex:construction2}
Let \(p=29\), \(q=841\), \(m=2\), and \(h=4\). Then
\(s=7\), \(L=4\), and \(\mathcal A_p=\{7,14,21,28\}\).
For \(P_{7,0},P_{7,833}\in\mathcal F_{\mathrm Q}\), the periodic
auto-AFs and the periodic cross-AF are shown in
Fig.~\ref{fig:construction2}. This parameter choice gives
\(\bigl(3364,841,841,841,(-4,4)\times(-841,841)\bigr)\)-LAZ-DRCSS.
\end{example}

\begin{corollary}\label{cor:quadratic}
For Construction~\ref{constr:quadratic}, the periodic and
aperiodic optimality factors are
\[
\rho^{2}
=
\frac{qLh-1}{q(Lh-1)}
\]
and
\[
\widehat{\rho}^{\,2}
=
\frac{(q+h-1)(qLh-1)}
{q[q(Lh-1)-h+1]},
\]
respectively.
If \(p\to\infty\), then $\rho\longrightarrow1$.
Moreover, if \(p\to\infty\) and \(h=o(q)\), then
\(\widehat{\rho}\longrightarrow1\). For fixed \(m\),
the aperiodic condition imposes an additional restriction only
when \(m=1\), where it becomes \(h=o(p)\);
for \(m\geq2\), \(h=o(q)\) holds automatically as \(p\to\infty\).
\end{corollary}

\begin{proof}
By Theorem~\ref{thm:quadratic},
\(\theta_{\max}=\widehat{\theta}_{\max}=q\). Substituting
\(K=qL\), \(M=N=Z_y=q\), and \(Z_x=h\) into
\eqref{eq:periodic-bound} gives
\begin{align*}
\theta_{\opt}
&=q\sqrt{q}
\sqrt{\frac{Lh-1}{qLh-1}},
\end{align*}
which yields the displayed expression for \(\rho\). Similarly,
substitution
into \eqref{eq:aperiodic-bound} gives
\begin{equation*}
\widehat{\theta}_{\opt}
=q^{3/2}
\sqrt{
\frac{\frac{qLh}{q+h-1}-1}{qLh-1}
},
\end{equation*}
which yields the displayed expression for \(\widehat{\rho}^{\,2}\).
Put
\[
f(x)=\frac{x(p-2x)}{2x-1},\qquad x\ge1.
\]
Its derivative
\[
f'(x)=-\frac{4x^2-4x+p}{(2x-1)^2}<0,
\]
so \(f\) is decreasing. Since \(2h-1\le p-2<p-1\),
we have \(L\ge1\). If \(L=1\), then \(h>(p+1)/4\),
and hence \(Lh=h>(p+1)/4\).

It remains to consider \(L\ge2\). Then \(h\le(p+1)/4\).
Since
\[
L=\left\lfloor\frac{p-1}{2h-1}\right\rfloor
\ge\frac{p-2h}{2h-1},
\]
the monotonicity of \(f\) gives
\[
Lh\ge f(h)
\ge f\left(\frac{p+1}{4}\right)
=\frac{p+1}{4}.
\]
Combining this with the case \(L=1\), we obtain
\(Lh\ge(p+1)/4\) in all cases. In particular,
\(Lh\to\infty\), and
\begin{equation*}
\rho^{2}
=1+\frac{q-1}{q(Lh-1)}\longrightarrow1.
\end{equation*}
If \(p\to\infty\) and \(h=o(q)\), then \(Lh\to\infty\).
Dividing the numerator and denominator of
the displayed expression for \(\widehat{\rho}^{\,2}\) by \(q^{2}\) gives
\begin{equation*}
\widehat{\rho}^{\,2}
=\frac{\left(1+\frac{h-1}{q}\right)\left(Lh-\frac1q\right)}
{Lh-1-\frac{h-1}{q}}
\longrightarrow1.
\end{equation*}
\end{proof}

\begin{corollary}
Fix \(m\geq1\) and \(0<\alpha<1\).
Let \(p\geq5\) be a prime satisfying
\(p^{\alpha}\leq(p-1)/2\), and put
\(h_p=\lceil p^{\alpha}\rceil\) and \(q=p^m\). Then
\(2\leq h_p\leq(p-1)/2\). Define
\[
L_p=\left\lfloor\frac{p-1}{2h_p-1}\right\rfloor.
\]
Then Construction~\ref{constr:quadratic} with \(h=h_p\) is a
periodic asymptotically optimal
\(\bigl(qL_p,q,q,q,\Pi_{\mathrm{Q}}\bigr)\)-LAZ-DRCSS. Since
\(\alpha<1\) implies \(h_p=o(p)\), and \(q\geq p\) gives
\(h_p=o(q)\), it is also aperiodic asymptotically optimal with the
same parameters.
\end{corollary}

\begin{proof}
Since \(L_ph_p\to\infty\), the conclusion follows from Theorem \ref{thm:quadratic} and Corollary \ref{cor:quadratic}.
\end{proof}
\subsection{The third construction}
Let \(q=p^{m}\) be an arbitrary prime power with $m>1$. Choose \(N\mid(q-1)\) with \(N\geq3\), and choose
a divisor \(z\) of \(N\) such that \(z\geq3\). Put
$
e=\frac{N}{z}.
$
Let \(\beta\in\Fq^{*}\) be primitive and let \(\xi=\beta^{(q-1)/N}\).
Let \(\operatorname{Tr}_{q/p}\) denote the field trace from \(\Fq\) to \(\Fp\), and define the additive character
\begin{equation}
\chi(z)=\omega_p^{\operatorname{Tr}_{q/p}(z)},\qquad z\in\Fq.
\label{eq:additive-character}
\end{equation}
The subgroup \(H_e=\langle\xi^{e}\rangle\) has order \(z\). Let
\(\Lambda\) be a transversal of \(\Fq^{*}/H_e\), so that
\(|\Lambda|=(q-1)/z\), and define
\begin{equation*}
\mathcal F_e
=\left\{
\lambda x^{e}+c x^{e+1}:
\lambda\in\Lambda,\ c\in\Fq
\right\}.
\end{equation*}
The coefficients of \(x^{e}\) and \(x^{e+1}\) give the exact family size
\[
|\mathcal F_e|
=\frac{q-1}{z}q.
\]

\begin{construction}
\label{constr:coset}
For each \(f\in\mathcal F_{e}\) and \(\ell\in\Fq\), define
\begin{equation*}
c_{f,\ell}(t)=\chi\!\left(\ell f(\xi^{t})\right),
\qquad 0\leq t<N,
\end{equation*}
where \(\chi\) is the additive character in
\eqref{eq:additive-character}. Form the ordered DRCS
\(\mathbf C_f=(c_{f,\ell})_{\ell\in\Fq}\) and the family
\[
\mathcal C=\{ \mathbf C_f:f\in\mathcal F_{e}\}.
\]
Choose
\begin{equation*}
\Pi=(-z,z)\times(-N,N).
\end{equation*}
\end{construction}

\begin{lemma}
\label{lem:coset-nonvanishing}
Let \(f,g\in\mathcal F_{e}\) have coefficients of \(x^{e}\) and
\(x^{e+1}\) given by \((\lambda,c)\) and \((\lambda',c')\), respectively.
For
every nontrivial pair and every \(|\tau|<z\),
\[
P_{f,g,\tau}(x)=f(x)-g(\xi^{\tau}x)
\]
has at most one root in \(H=\langle\xi\rangle\).
\end{lemma}

\begin{proof}
The coefficients of \(x^{e}\) and \(x^{e+1}\) in \(P_{f,g,\tau}\) are
\begin{equation*}
A=\lambda-\lambda'\xi^{e\tau},
\qquad
B=c-c'\xi^{(e+1)\tau}.
\end{equation*}
If \(A=0\), then \(\lambda H_e=\lambda' H_e\), and the two transversal
representatives satisfy \(\lambda=\lambda'\). Since \(\xi^{e}\) has order
\(z\), the condition \(|\tau|<z\) then forces \(\tau=0\). For
$f\ne g$, this gives \(c\neq c'\), and hence \(B\neq0\).
When \(A=0\), \(P_{f,g,\tau}=B x^{e+1}\), which has no root in \(H\).

It remains to consider \(A\neq0\). Then
\[
P_{f,g,\tau}(x)
=x^{e}\left(A+B x\right).
\]
The factor \(x^{e}\) is nonzero on \(H\).  Therefore \(A+B x=0\) has at most one
solution in \(H\). The lemma follows.
\end{proof}
\begin{theorem}
\label{thm:coset}
Construction~\ref{constr:coset} is a periodic and aperiodic
\begin{equation*}
\left(\frac{q(q-1)}{z},q,N,q,\Pi\right)
\text{-LAZ-DRCSS}
\end{equation*}
with
\(\theta_{\max}=\widehat{\theta}_{\max}=q\).
\end{theorem}

\begin{proof}
The cardinalities \(K=q(q-1)/z\) and \(M=q\) follow from
Construction~\ref{constr:coset}. We prove the aperiodic case for
\(0\leq\tau<N\) while the periodic case is analogous.

Consider two ordered DRCSs \(\mathbf C_f\) and \(\mathbf C_g\), where
\(f,g\in\mathcal F_e\). By the definition of the aperiodic ambiguity
function and the sequence definition in Construction~\ref{constr:coset},
\begin{align*}
&\widehat{AF}_{\mathbf C_f,\mathbf C_g}(\tau,\nu)\\
&\quad=\sum_{t=0}^{N-1-\tau}\omega_N^{\nu t}
\sum_{\ell\in\Fq}
\chi\!\left(\ell\left(f(\xi^{t})
-g(\xi^{t+\tau})\right)\right).
\end{align*}
By orthogonality, the inner character sum equals
\(q\) or $0$. Define a set
\[
\mathcal Z_{f,g}(\tau)
=\left\{t\in\ZN:f(\xi^{t})=g(\xi^{t+\tau})\right\}.
\]
Then
\[
\widehat{AF}_{\mathbf C_f,\mathbf C_g}(\tau,\nu)
=q\sum_{t\in\mathcal Z_{f,g}(\tau)\cap\{0,\ldots,N-1-\tau\}}
\omega_N^{\nu t}.
\]

Except for the trivial auto case \(f=g\) and \(\tau=0\),
Lemma~\ref{lem:coset-nonvanishing} shows that
\(|\mathcal Z_{f,g}(\tau)|\leq1\). Since
\(|\omega_N^{\nu t}|=1\), it follows that
\[
\left|\widehat{AF}_{\mathbf C_f,\mathbf C_g}(\tau,\nu)\right|
\leq q|\mathcal Z_{f,g}(\tau)\cap\{0,\ldots,N-1-\tau\}|\leq q.
\]
The remaining auto case is \(f=g\) and \(\tau=0\), for which
\[
\widehat{AF}_{\mathbf C_f}(0,\nu)
=q\sum_{t=0}^{N-1}\omega_N^{\nu t}
=
\begin{cases}
qN, & \nu=0,\\
0, & \nu\neq0.
\end{cases}
\]
The point $(\tau,\nu)=(0,0)$ is excluded from the auto-ambiguity maximum.
Therefore, \(\widehat{\theta}_{\max}\leq q\).

For equality, choose any \(\lambda\in\Lambda\) and define
\[
f(x)=\lambda x^{e}+\lambda(\xi^{-e}-1)\xi^{-1}x^{e+1},
\qquad
g(x)=\lambda x^{e}.
\]
At \(\tau=1\),
\[
g(x)-f(\xi x)
=\lambda(1-\xi^{e})x^{e}(1-x).
\]
The only solution in \(H\) is \(x=1\), which corresponds to
\(t=0\). Thus the aperiodic cross-ambiguity of
\(\mathbf C_g\) and \(\mathbf C_f\) at \((\tau,\nu)=(1,0)\) has
magnitude \(q\). This point is nontrivial and lies in \(\Pi\), so
\(\widehat{\theta}_{\max}=q\).
\end{proof}

\begin{figure*}[!t]
\centering
\subfigure[Auto-AF of \(\mathbf C_f\)]{%
\includegraphics[width=0.30\linewidth]{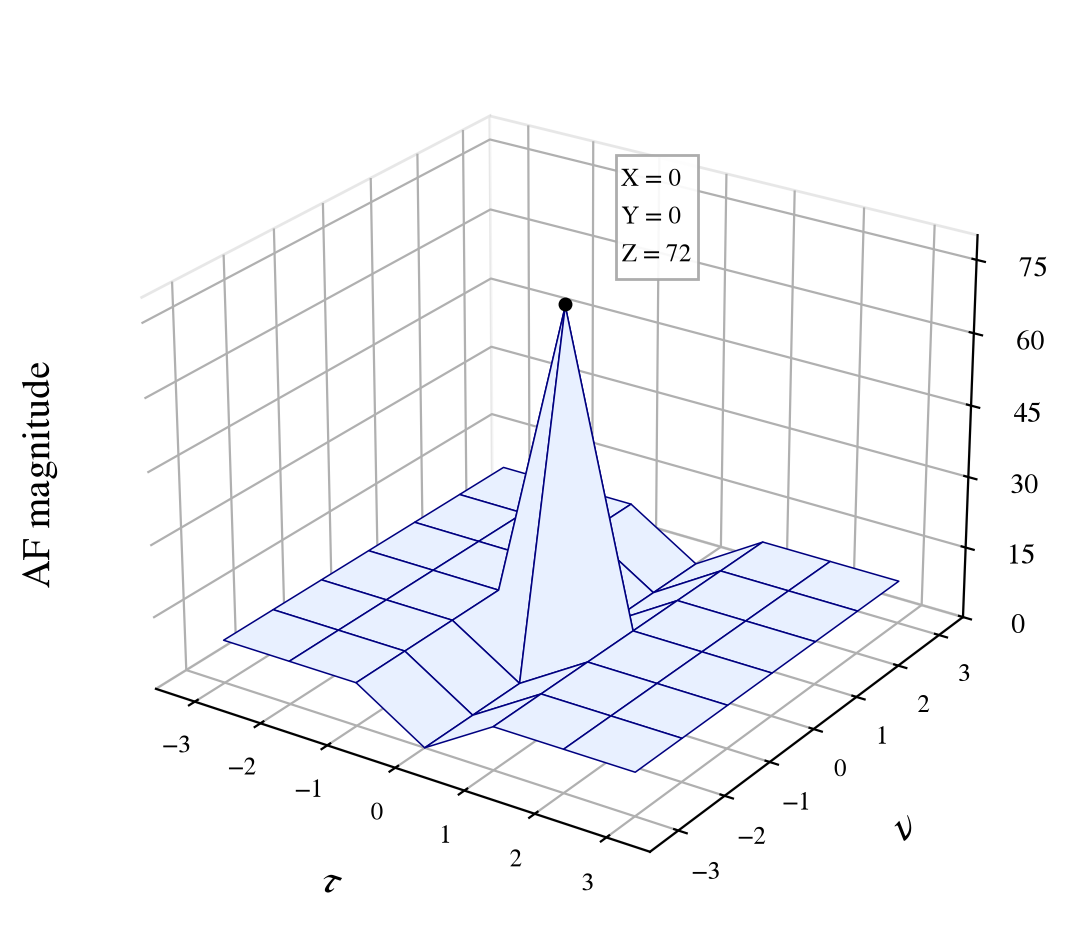}}
\hfill
\subfigure[Auto-AF of \(\mathbf C_g\)]{%
\includegraphics[width=0.30\linewidth]{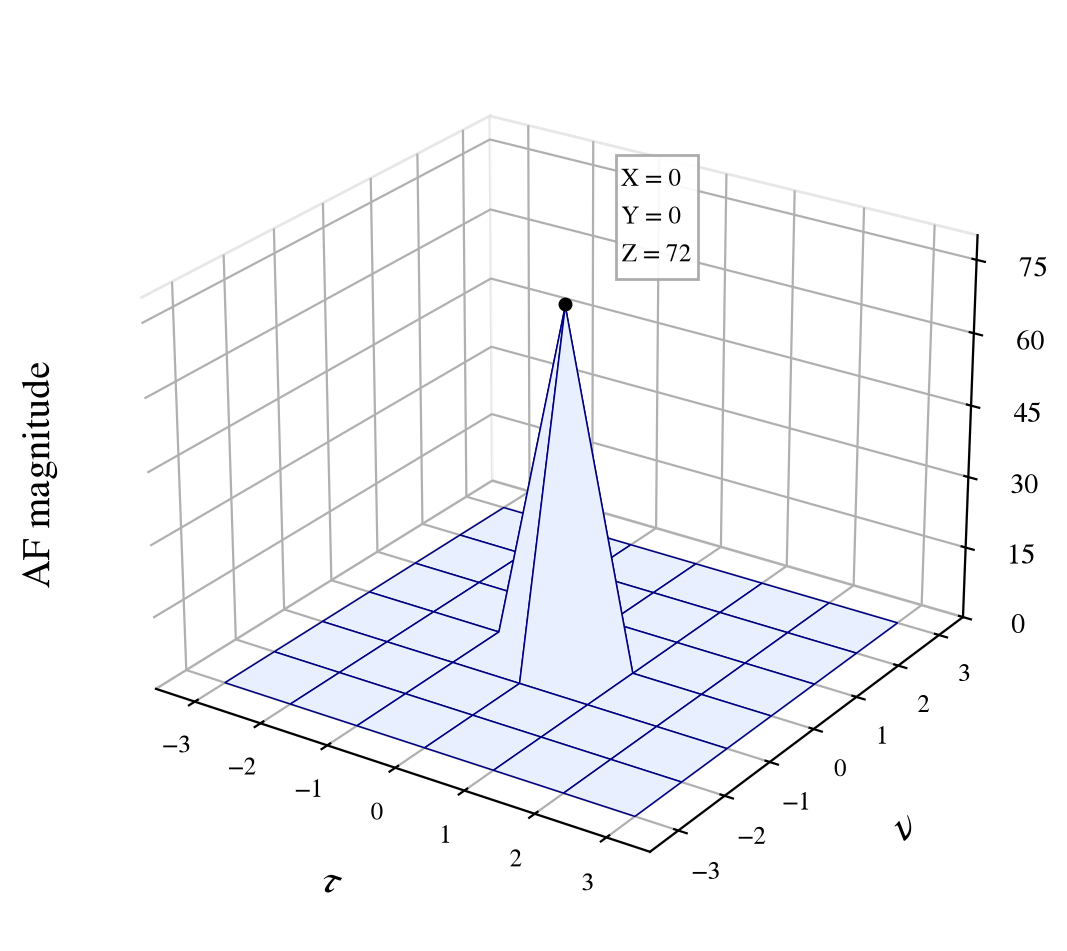}}
\hfill
\subfigure[Cross-AF of \(\mathbf C_f\) and \(\mathbf C_g\)]{%
\includegraphics[width=0.30\linewidth]{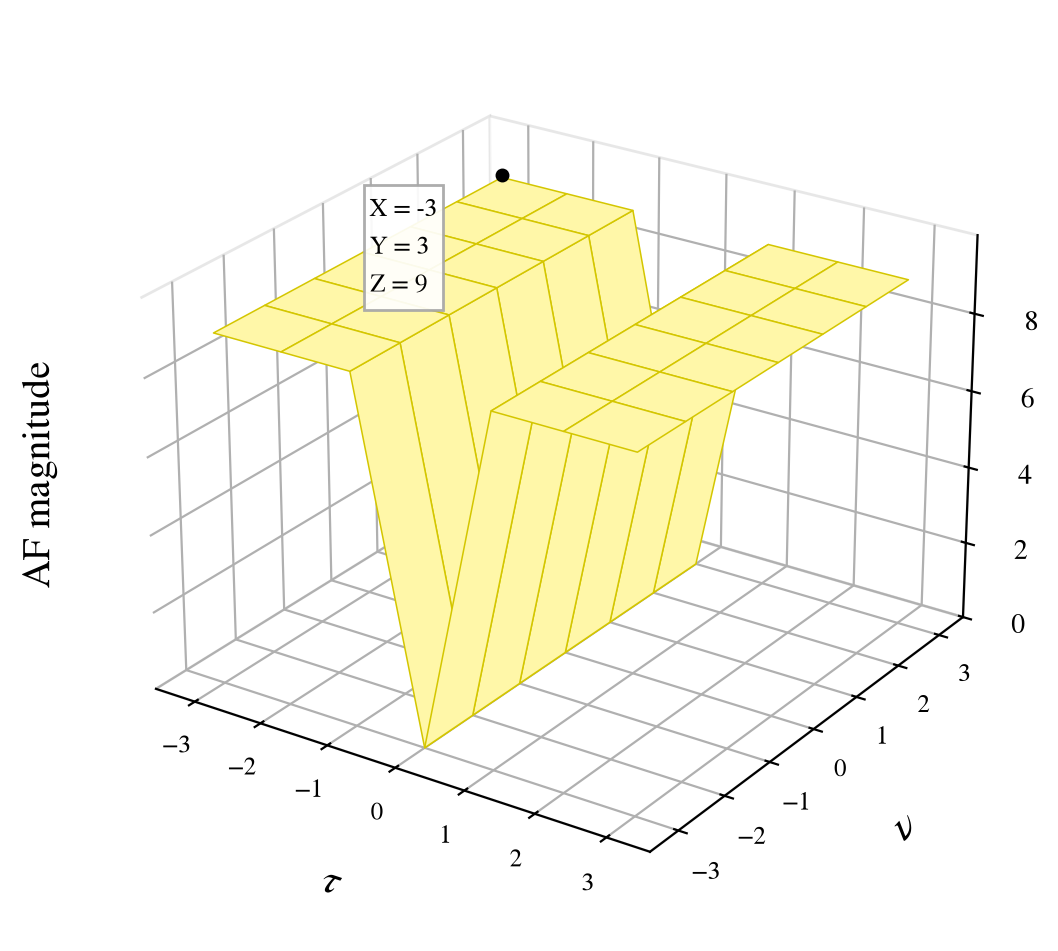}}
\caption{Periodic ambiguity functions of \(\mathbf C_f\) and \(\mathbf C_g\) in Example~\ref{ex:construction3}.}
\label{fig:construction3}
\end{figure*}

\begin{example}\label{ex:construction3}
Let \(q=9\), \(N=8\), and \(z=4\), so that
\(p=3\), \(m=2\), and \(e=2\). Write
\(\mathbb F_9=\mathbb F_3[\beta]\) with \(\beta^2+\beta+2=0\) and
take \(\xi=\beta\). Then \(H=\langle\beta\rangle\) has order
\(8\). With \(\lambda=1\), set
\[
g(x)=x^2,\qquad f(x)=x^2+\beta^6x^3.
\]
The periodic auto-AFs of \(\mathbf C_f\) and
\(\mathbf C_g\), together with their periodic cross-AF, are
shown in Fig.~\ref{fig:construction3}. This parameter choice
gives \(\bigl(18,9,8,9,(-4,4)\times(-8,8)\bigr)\)-LAZ-DRCSS.
\end{example}

Put $N=q-1$.
By Theorem~\ref{thm:coset}, we have
\begin{equation}
\left(
\frac{q(q-1)}{z},q,q-1,q,\Pi
\right)
\text{-LAZ-DRCSS},
\label{eq:binomial-general-tuple}
\end{equation}
with \(\Pi=(-z,z)\times(-(q-1),q-1)\).
\begin{samepage}
\begin{corollary}
\label{cor:binomial}
Let \(q=p^{m}\) with \(m>1\), and let
\(z\geq3\) divide \(q-1\). Along the family
\eqref{eq:binomial-general-tuple}, for every \(q>3\),
\[
\rho
=\sqrt{\frac{q(q-1)-1}{(q-1)(q-2)}},
\]
and
\[
\widehat{\rho}^{\,2}
=
\frac{(q+z-2)\bigl(q(q-1)-1\bigr)}
{(q-1)\bigl((q-1)(q-2)-z+1\bigr)}.
\]
If \(q\to\infty\), then $\rho\longrightarrow1$. Moreover,
$\widehat{\rho}\longrightarrow1$
whenever $z=o(q)$.
\end{corollary}
\end{samepage}

\begin{proof}
Here \(KZ_x=q(q-1)\), \(M=q\), \(N=Z_y=q-1\), and
\(\theta_{\max}=\widehat{\theta}_{\max}=q\). Substitution into the
periodic lower bound gives
\[
\theta_{\opt}
=q\sqrt{q-1}
\sqrt{\frac{q-2}{q(q-1)-1}},
\]
which proves the displayed expression for \(\rho\).

For the aperiodic bound,
\[
\widehat{\theta}_{\opt}
=q\sqrt{q-1}
\sqrt{
\frac{\frac{(q-1)^{2}}{q+z-2}-1}
{q(q-1)-1}
}.
\]
Dividing \(q\) by this expression yields the displayed exact
formula for \(\widehat{\rho}^{\,2}\).
The first expression is independent of \(z\) and tends to one.
If \(z=o(q)\), then
\begin{equation*}
q+z-2=(1+o(1))q
\end{equation*}
and
\begin{equation*}
(q-1)\bigl((q-1)(q-2)-z+1\bigr)
=(1+o(1))q^{3}.
\end{equation*}
Together with \(q(q-1)-1=(1+o(1))q^{2}\), this gives
\(\widehat{\rho}^{\,2}\to1\).
\end{proof}
\subsection{The fourth construction}
Let \(q=p^{m}>3\). Choose \(N\mid(q-1)\) with \(N\geq3\), and
choose a divisor \(z\) of \(N\) such that \(z\geq3\). Put
\(
e=\frac{N}{z}.
\)
Let \(\beta\in\Fq^{*}\) be primitive and let
\(\xi=\beta^{(q-1)/N}\). Thus \(H=\langle\xi\rangle\) has
order \(N\). Define a set
\begin{equation}
\mathcal A_z=\left\{\xi^{zj}:0\leq j<\frac{N}{z}\right\}.
\label{eq:separated-poles}
\end{equation}
Then \(|\mathcal A_z|=e\) and \(\mathcal A_z\subset H\subset\Fq^{*}\).
If \(a,b\in\mathcal A_z\) and
\(|\tau|<z\), then
$
b=\xi^{\tau}a
$
holds only for \(a=b\) and \(\tau=0\). Indeed,
\(\xi^{z(j'-j)}=\xi^{\tau}\) implies
\(\tau\equiv z(j'-j)\pmod N\). The representative
\(|\tau|<z\) therefore forces \(\tau=0\) and \(j=j'\).

Let \(\phi:\mathbb P^1(\Fq)\to\mathbb Z_{q+1}\) be an arbitrary
bijection. For \(\lambda\in\Fq^{*}\) and \(a\in\mathcal A_z\), define
a map
\begin{equation*}
f_{\lambda,a}(x)=\frac{\lambda}{x-a}\in\mathbb P^1(\Fq),
\qquad f_{\lambda,a}(a)=\infty,
\end{equation*}
with the usual convention \(f_{\lambda,a}(\infty)=0\).

Define a function family
\begin{equation*}
\mathcal F_z=
\left\{f_{\lambda,a}:\lambda\in\Fq^{*},\ a\in\mathcal A_z\right\}.
\end{equation*}
The parameter pairs give the exact family size
\[
|\mathcal F_z|
=(q-1)\frac{N}{z}.
\]

\begin{construction}
\label{constr:projective}
For each \(f\in\mathcal F_z\) and \(\ell\in\mathbb Z_{q+1}\), define
\begin{equation*}
c_{f,\ell}(t)
=\omega_{q+1}^{\,\ell\phi(f(\xi^t))},
\qquad 0\leq t<N.
\end{equation*}
Form the ordered DRCS
\begin{equation*}
\mathbf C_f=\left(c_{f,\ell}\right)_{\ell\in\mathbb Z_{q+1}},
\end{equation*}
and the family
\[
\mathcal C_z=\{\mathbf C_f:f\in\mathcal F_z\}.
\]
Choose
\begin{equation*}
\Pi_z=(-z,z)\times(-N,N).
\end{equation*}
\end{construction}

\begin{lemma}
\label{lem:projective-collision}
Let \(f_{\lambda,a},f_{\mu,b}\in\mathcal F_z\). For every
nontrivial pair and every \(|\tau|<z\), the polynomial
\[
P_{\lambda,a;\mu,b;\tau}(x)
=\lambda(\xi^{\tau}x-b)-\mu(x-a)
\]
has at most one root in \(H=\langle\xi\rangle\).
\end{lemma}

\begin{proof}
After clearing denominators, the equality
\(f_{\lambda,a}(x)=f_{\mu,b}(\xi^{\tau}x)\) is equivalent to
\(P_{\lambda,a;\mu,b;\tau}(x)=0\) for \(x\in H\). At the
poles \(x=a\) and \(\xi^{\tau}x=b\), both projective values
are \(\infty\) precisely when the polynomial vanishes, so the
same equivalence holds there.

Write
\begin{equation*}
P_{\lambda,a;\mu,b;\tau}(x)=Ax+B,
\qquad
A=\lambda\xi^{\tau}-\mu,
\qquad
B=\mu a-\lambda b.
\end{equation*}
If \(A=0\) and \(B=0\), then \(\mu=\lambda\xi^{\tau}\) and
\(b=\xi^{\tau}a\). By \eqref{eq:separated-poles} and
\(|\tau|<z\), this forces \(a=b\) and \(\tau=0\), after which
\(\mu=\lambda\). This is the trivial auto case. For a
nontrivial pair, \((A,B)\neq(0,0)\). If \(A=0\), then
\(P_{\lambda,a;\mu,b;\tau}=B\) has no root in \(H\). If
\(A\neq0\), the affine polynomial has at most one root in
\(H\). The lemma follows.
\end{proof}

\begin{theorem}
\label{thm:projective}
Construction~\ref{constr:projective} is a periodic and aperiodic
\begin{equation*}
\left(\frac{(q-1)N}{z},q+1,N,q+1,\Pi_z\right)
\text{-LAZ-DRCSS}
\end{equation*}
with $\Pi_z=(-z,z)\times (-N,N)$ and 
\(\theta_{\max}=\widehat{\theta}_{\max}=q+1\).
\end{theorem}

\begin{proof}
The cardinalities \(K=(q-1)N/z\) and \(M=q+1\) follow from
Construction~\ref{constr:projective}. We prove the aperiodic case
for \(0\leq\tau<N\) while the periodic case is analogous.

Consider two ordered DRCSs \(\mathbf C_f\) and \(\mathbf C_g\), where
\(f,g\in\mathcal F_z\). By the definition of the aperiodic ambiguity
function and the sequence definition in Construction~\ref{constr:projective},
\begin{align*}
&\widehat{AF}_{\mathbf C_f,\mathbf C_g}(\tau,\nu)\\
&\quad=\sum_{t=0}^{N-1-\tau}\omega_N^{\nu t}
\sum_{\ell\in\mathbb Z_{q+1}}
\omega_{q+1}^{\ell(\phi(f(\xi^t))-\phi(g(\xi^{t+\tau})))}.
\end{align*}
By orthogonality, the inner character sum equals
\(q+1\) or $0$. Define a set
\[
\mathcal Z_{f,g}(\tau)
=\left\{t\in\ZN:f(\xi^t)=g(\xi^{t+\tau})\right\}.
\]
Then
\[
\widehat{AF}_{\mathbf C_f,\mathbf C_g}(\tau,\nu)
=(q+1)\sum_{t\in\mathcal Z_{f,g}(\tau)\cap\{0,\ldots,N-1-\tau\}}
\omega_N^{\nu t}.
\]

Except for the trivial auto case \(f=g\) and \(\tau=0\),
Lemma~\ref{lem:projective-collision} shows that
\(|\mathcal Z_{f,g}(\tau)|\leq1\). Since
\(|\omega_N^{\nu t}|=1\), it follows that
\[
\begin{aligned}
\left|\widehat{AF}_{\mathbf C_f,\mathbf C_g}(\tau,\nu)\right|
&\leq(q+1)
\left|\mathcal Z_{f,g}(\tau)\cap\{0,\ldots,N-1-\tau\}\right|\\
&\leq q+1.
\end{aligned}
\]
The remaining auto case is \(f=g\) and \(\tau=0\), for which
\[
\widehat{AF}_{\mathbf C_f}(0,\nu)
=(q+1)\sum_{t=0}^{N-1}\omega_N^{\nu t}
=
\begin{cases}
(q+1)N, & \nu=0,\\
0, & \nu\neq0.
\end{cases}
\]
The point $(\tau,\nu)=(0,0)$ is excluded from the auto-ambiguity maximum.
Therefore, \(\widehat{\theta}_{\max}\leq q+1\).

For equality, choose any \(a\in\mathcal A_z\) and distinct
\(\lambda,\mu\in\Fq^{*}\). At \(x=a\), both
\(f_{\lambda,a}(x)\) and \(f_{\mu,a}(x)\) equal \(\infty\). For
\(x\in H\setminus\{a\}\),
\[
f_{\lambda,a}(x)-f_{\mu,a}(x)
=\frac{\lambda-\mu}{x-a}\neq0.
\]
Thus \(x=a\) is the unique solution at \(\tau=0\). The
corresponding aperiodic cross-ambiguity at \((\tau,\nu)=(0,0)\)
has magnitude \(q+1\). This point is nontrivial and lies in
\(\Pi_z\), so \(\widehat{\theta}_{\max}=q+1\).
\end{proof}

\begin{figure*}[!t]
\centering
\subfigure[Auto-AF of \(\mathbf C_{f_{1,1}}\)]{%
\includegraphics[width=0.30\linewidth]{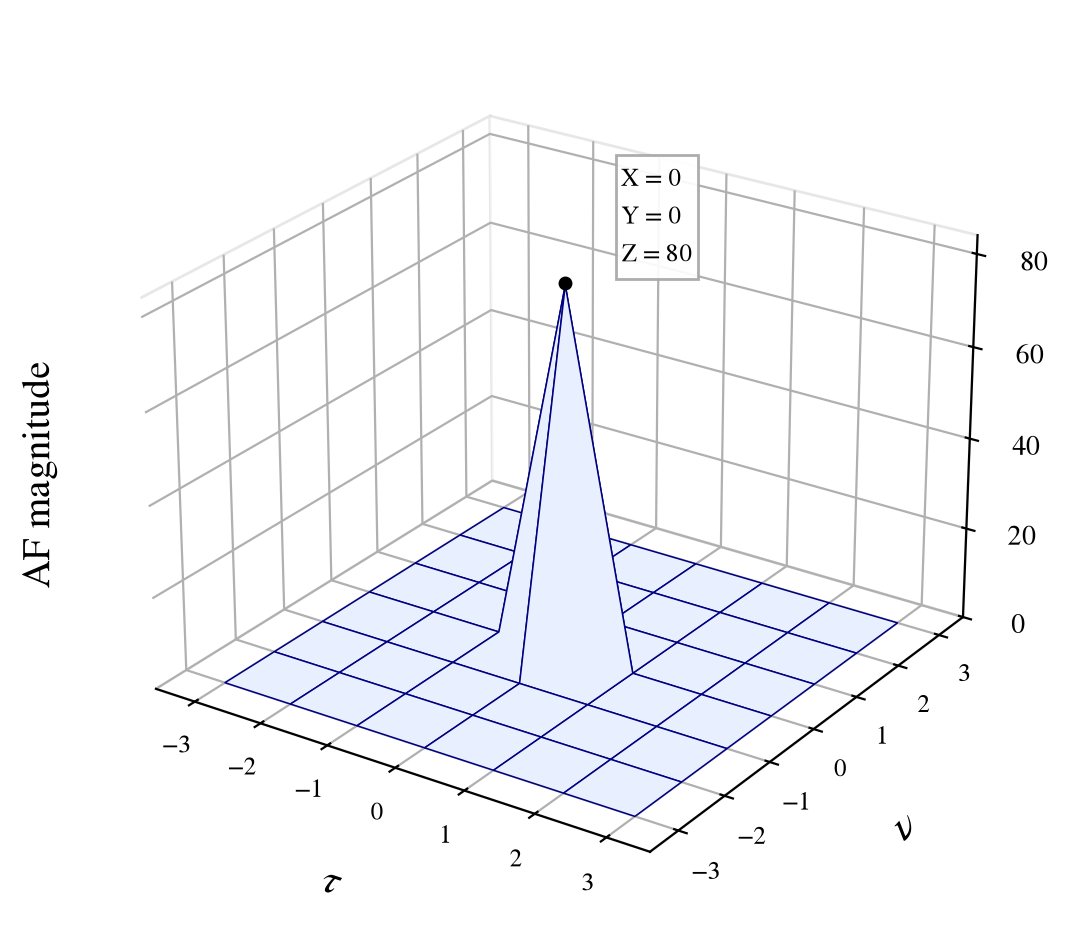}}
\hfill
\subfigure[Auto-AF of \(\mathbf C_{f_{\beta,1}}\)]{%
\includegraphics[width=0.30\linewidth]{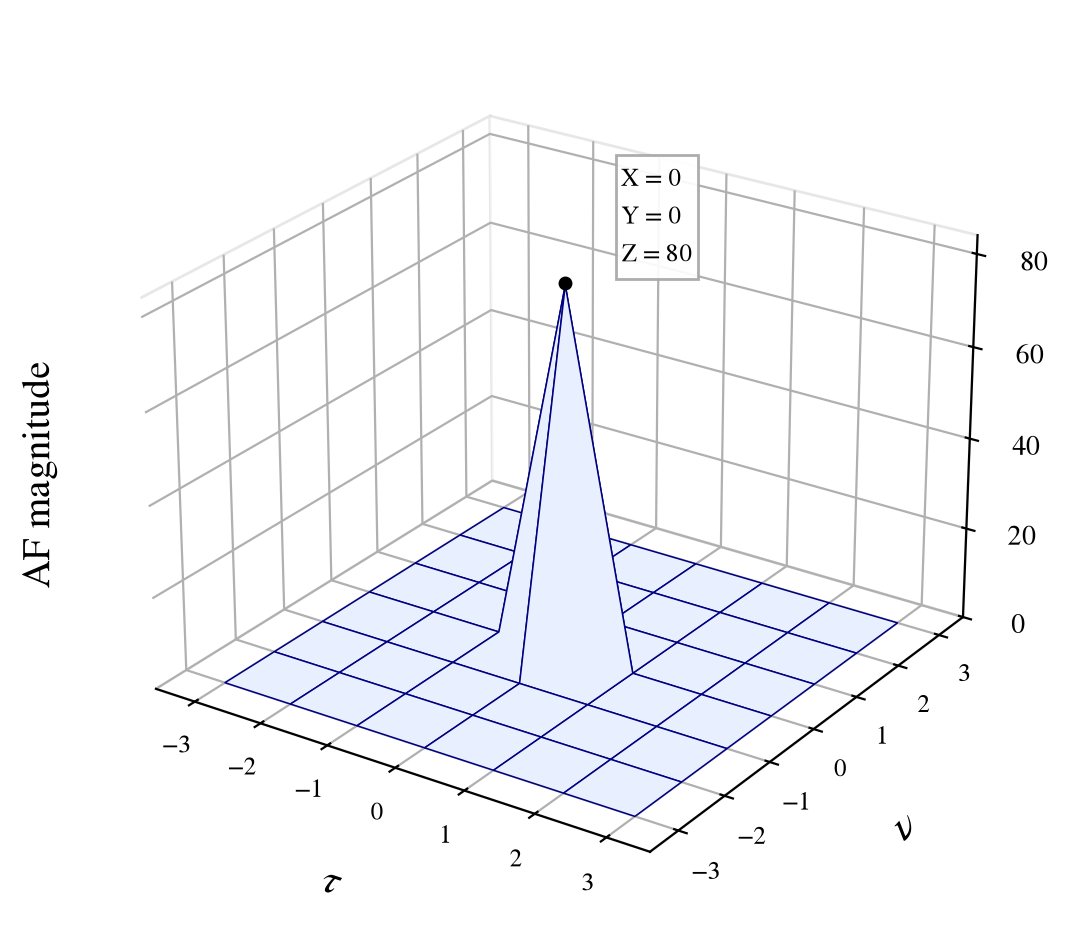}}
\hfill
\subfigure[Cross-AF of \(\mathbf C_{f_{1,1}}\) and \(\mathbf C_{f_{\beta,1}}\)]{%
\includegraphics[width=0.30\linewidth]{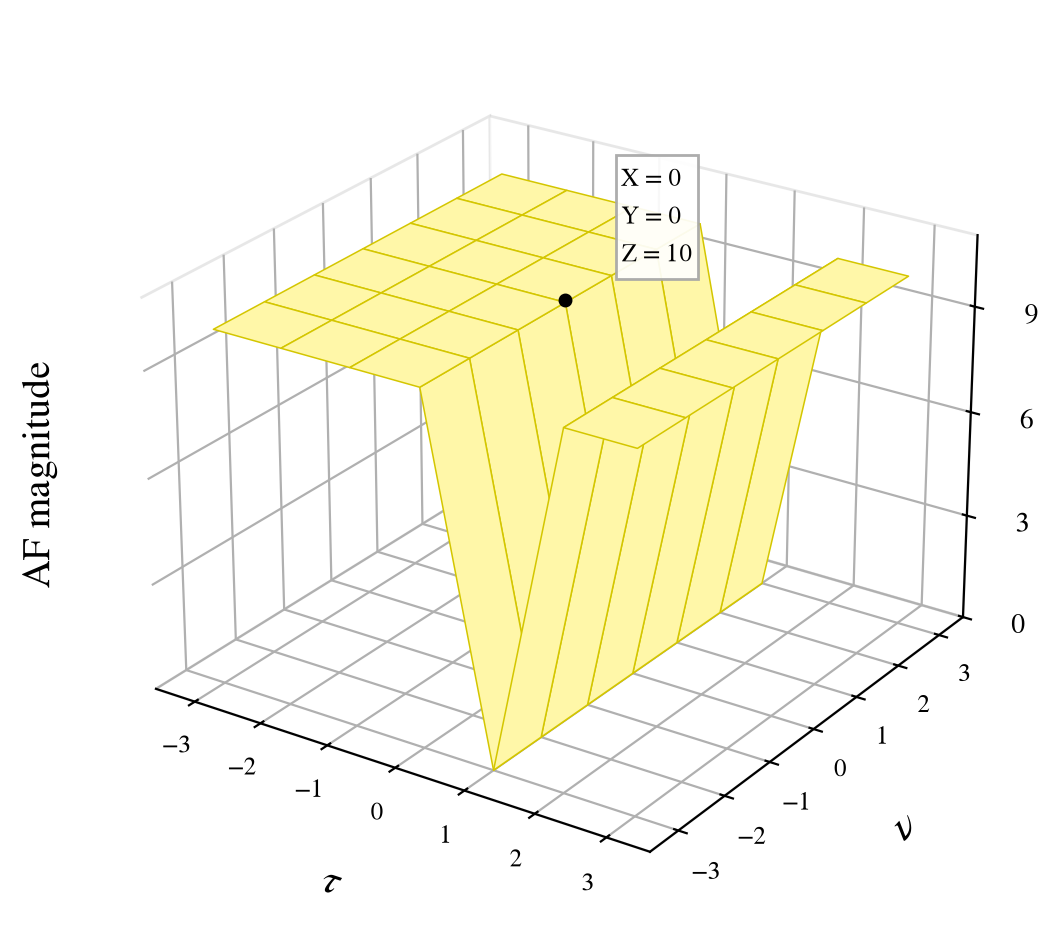}}
\caption{Periodic ambiguity functions of \(\mathbf C_{f_{1,1}}\) and \(\mathbf C_{f_{\beta,1}}\) in Example~\ref{ex:construction4}.}
\label{fig:construction4}
\end{figure*}

\begin{example}\label{ex:construction4}
Let \(q=9\), \(N=8\), and \(z=4\), with \(\mathbb F_9\) and
\(\beta\) as in Example~\ref{ex:construction3}. Then
\(\mathcal A_z=\{1,\beta^4\}=\{1,-1\}\). Choose the
common pole \(a=1\) and the residues
\(\lambda=1\) and \(\mu=\beta\). For definiteness,
identify \(a+b\beta\) with \(a+3b\) and set
\(\phi(\infty)=9\). The periodic auto-AFs of
\(\mathbf C_{f_{1,1}}\) and \(\mathbf C_{f_{\beta,1}}\), together
with their periodic cross-AF, are shown in
Fig.~\ref{fig:construction4}. This parameter choice gives
\(\bigl(16,10,8,10,(-4,4)\times(-8,8)\bigr)\)-LAZ-DRCSS.
\end{example}

Put \(N=q-1\). By Theorem~\ref{thm:projective}, we have
\begin{equation*}
\left(
\frac{(q-1)^2}{z},q+1,q-1,q+1,\Pi_z
\right)
\text{-LAZ-DRCSS},
\end{equation*}
with \(\Pi_z=(-z,z)\times(-(q-1),q-1)\).
\begin{samepage}
\begin{corollary}
\label{cor:projective-asymptotic}
Let \(q=p^{m}\), and let \(z\geq3\) divide \(q-1\).
Along the family above, for every \(q>3\),
\[
\rho^2=
\frac{(q+1)(q-2)}{(q-1)(q-3)},
\qquad
\widehat{\rho}^{\,2}=
\frac{q(q-2)}{(q-1)(B_q-1)},
\]
where
\[
B_q=\frac{(q-1)^3}{(q+1)(q+z-2)}.
\]
If \(q\to\infty\), then $\rho\longrightarrow1$. Moreover,
$\widehat{\rho}\longrightarrow1$ whenever $z=o(q)$.
\end{corollary}
\end{samepage}

\begin{proof}
Here \(Kz=(q-1)^2\), \(M=q+1\), \(Z_y=N=q-1\),
\(Z_x=z\), and
\(\theta_{\max}=\widehat{\theta}_{\max}=q+1\). For the
periodic bound, the factor inside the square root in
\eqref{eq:periodic-bound} has numerator
\(KzN/(MN)=(q-1)^2/(q+1)\). Substitution gives
\[
\theta_{\opt}^{2}
=\frac{(q^2-1)(q-3)}{q-2},
\]
which yields the first displayed identity. For the aperiodic
bound, the
corresponding factor is
\(B_q=KzN/(M(N+z-1))\), and
\[
\widehat{\theta}_{\opt}^{2}
=(q+1)^2(q-1)\frac{B_q-1}{q(q-2)},
\]
which gives the second identity.
The first expression is independent of \(z\) and tends to one.
If \(z=o(q)\), then
\begin{equation*}
B_q=(1+o(1))q,
\end{equation*}
and hence the second expression also tends to one.
\end{proof}

\begin{remark}
The conditions \(3\le z\mid(q-1)\) and \(z=o(q)\)
shared by Corollaries~\ref{cor:binomial} and
\ref{cor:projective-asymptotic} are compatible, and \(z\) need
not be constant. For every integer \(r\ge1\), put
$
q=p^{2r},z=p^{r}-1.
$
When \(p^{r}\ge4\), we have \(z\ge3\), and
$
z\mid (q-1).
$
Moreover,
$\frac{z}{q}=\frac{p^{r}-1}{p^{2r}}\to0$, whenever $p^{r}\to\infty.$
Thus \(z=o(q)\). Taking \(N=q-1\) therefore satisfies the
common parameter requirements of
Constructions~\ref{constr:coset} and~\ref{constr:projective}.
\end{remark}
\section{Conclusion}

This paper studied the design of LAZ-DRCSSs for both periodic
and aperiodic ambiguity functions and developed four constructions
with explicit parameter control. The first construction used linear
functions over prime fields. The second used quadratic functions with
a separated coefficient family. The third used binomial functions
over finite fields, while the fourth used fractional linear functions.
For every construction, the set size, flock size, sequence
length, LAZ widths, and periodic and aperiodic maximum ambiguity
magnitudes were determined explicitly, and asymptotic optimality
was established under the parameter conditions stated in the
corresponding corollaries with respect to the respective lower bounds.
The resulting families provide new parameter tradeoffs compared
with the known periodic and aperiodic LAZ-DRCSSs summarized
in Table~\ref{tab:parameters}.

\end{document}